\documentclass[%
 reprint,
 superscriptaddress,
 amsmath,amssymb,
 aps,
prd,
 floatfix,
]{revtex4-1}

 \makeatletter
\def\@fnsymbol#1{\ensuremath{\ifcase#1\or \dagger\or * \or \ddagger\or
   \mathsection\or \mathparagraph\or \|\or **\or \dagger\dagger
   \or \ddagger\ddagger \else\@ctrerr\fi}}
    \makeatother

\usepackage{braket}
\usepackage{textcomp}
\usepackage{gensymb}
\usepackage{physics}
\usepackage{multirow}
\usepackage{graphicx}
\usepackage{dcolumn}
\usepackage[normalem]{ulem}     
\usepackage{bm}
\usepackage{amsmath}
\usepackage{color}
\usepackage{float}
\usepackage{array,url,kantlipsum}
\usepackage{verbatim}
\usepackage{xcolor}
\newcolumntype{P}[1]{>{\centering\arraybackslash}p{#1}}
\usepackage{tabularx}
\usepackage{array}
\newcolumntype{M}[1]{>{\centering\arraybackslash}m{#1}}

\usepackage{outlines}

\usepackage{orcidlink}

\def\JGU{\small{Johannes Gutenberg-Universit\"at Mainz, 55128 Mainz, Germany}}
\def\HIM{\small{Helmholtz Institute Mainz, 55099 Mainz, Germany}}
\def\GSI{\small{GSI Helmholtzzentrum für Schwerionenforschung GmbH, 64291 Darmstadt, Germany}}
\def\IBS{\small{Dark Matter Axion Group, Institute for Basic Science, Daejeon 34126, Republic of Korea}}

\def\UCB{\small{Department of Physics, University of California, Berkeley, California 94720, USA}}
\def\SCU{\small{The Oskar Klein Centre, Department of Physics, Stockholm University, AlbaNova, SE-10691 Stockholm, Sweden}}
\def\INFN{\small{INFN, Sezione di Padova, 35131 Padova, Italy}}

\begin{document}
\preprint{APS/123-QED}

\title{Effect of the stochastic nature of the axion on cavity haloscope experiments} 
\author{Younggeun Kim\orcidlink{0000-0001-7297-8110}}
\email{younggeunkim93@ibs.re.kr}
\affiliation{\IBS}
\affiliation{\JGU}
\affiliation{\HIM}
\author{Danho Ahn\orcidlink{0000-0003-2224-9467}}
\affiliation{\INFN}
\author{Dmitry Budker\orcidlink{0000-0002-7356-4814}}
\affiliation{\JGU}
\affiliation{\HIM}
\affiliation{\GSI}
\affiliation{\UCB}
\author{Daniel Gavilan-Martin\orcidlink{0009-0007-9321-1876}}
\affiliation{\JGU}
\affiliation{\HIM}
\affiliation{\GSI}
\author{Junu Jeong\orcidlink{0000-0003-0194-9587}}
\affiliation{\SCU}
\author{Arne Wickenbrock\orcidlink{0000-0001-5540-7519}}
\affiliation{\JGU}
\affiliation{\HIM}
\affiliation{\GSI}


\begin{abstract}
Axion cavity haloscopes search for axion dark matter through its conversion into microwave photons in a resonant cavity. Because the axion mass is unknown, the scan rate, the speed at which a wide frequency range is covered at a given sensitivity, is the figure of merit of these experiments. It is conventionally estimated with a fixed required signal-to-noise ratio (RSNR) of about 5.0. This value assumes that many independent measurements are averaged, so that the statistics are Gaussian, and that the axion signal has a fixed strength. With high-quality-factor cavities, quantum-limited amplifiers, and single-photon detectors, however, the target sensitivity can be reached with only a few independent measurements. Nor does the axion signal have a fixed strength: the axion-induced power fluctuates because the axion field is a random superposition of many waves. We compute the RSNR from the explicit statistical distributions of the measured power and photon counts for linear-amplifier and single-photon-detector readouts, respectively. As the number of independent measurements decreases, the RSNR rises well above 5.0 and reaches about 90 for a single independent measurement. The resulting scan rate saturates at high cavity quality factor, and the optimal operating point shifts to fewer averages and stronger antenna coupling. For CAPP-12TB-like configurations at the Kim--Shifman--Vainshtein--Zakharov (KSVZ) coupling and a cavity quality factor of $10^7$, the fixed-RSNR estimate exceeds the linear-amplifier scan rate by up to a factor of about 10. Sensitivity projections for such experiments should therefore use these explicit distributions, with the stochastic nature of the axion included.
\end{abstract}
\maketitle

\section{Introduction}

Quantum chromodynamics (QCD) allows the strong interaction to violate charge-parity (CP) symmetry, yet no such violation has been observed. The axion was proposed as a solution to this strong CP problem\,\cite{PecceiQuinn:PRL:1977,PecceiQuinn:1977prd} and subsequently identified as a dark-matter candidate\,\cite{Preskill:PLB:1983,Abbott:PLB:1983,Dine:PLB:1983}. It can be searched for through its conversion into detectable signals\,\cite{Sikivie_RevModPhys.93.015004}. One of the most established experimental platforms is the cavity haloscope\,\cite{Sikivie1983PRL,Sikivie1985PRD}, in which axion dark matter is converted into microwave photons in a resonant cavity placed in a strong magnetic field. Since the axion mass is unknown, the cavity resonance must be tuned step by step across a wide frequency range, and the experimental figure of merit is the scan rate\,\cite{ALKENANY201711}, i.e., the frequency range covered per unit time at a target axion--photon coupling\,\cite{2020JCAP...03..066K,universe12040106}. The scan rate increases with the conversion volume, the magnetic field, and the cavity quality factor, and it decreases with increasing readout noise.

The targets of these searches are set by two benchmark models of the QCD axion: the Kim--Shifman--Vainshtein--Zakharov (KSVZ) model\,\cite{kim1979weak,shifman1980can}, in which the axion couples to hadrons through new heavy quarks, and the Dine--Fischler--Srednicki--Zhitnitsky (DFSZ) model\,\cite{dine1981simple,zhitnitskii1980possible}, in which it couples directly to ordinary quarks and leptons. For a given axion mass, the axion--photon coupling of the DFSZ model is smaller than that of the KSVZ model by a factor of about 2.7 in their conventional versions. Because the scan rate scales with the fourth power of the coupling, reaching the DFSZ benchmark takes roughly 50 times longer per frequency step. Low-noise amplification has enabled searches at the KSVZ coupling, and in some frequency ranges searches have approached or reached the DFSZ coupling\,\cite{PhysRevLett.118.061302,PhysRevLett.133.051802,PhysRevX.14.031023,PhysRevLett.134.111002}.

Whether an axion is detected at a given frequency step is decided by a statistical test. Following Ref.\,\cite{universe12040106}, we take as the null hypothesis that an axion signal of the target strength is present. Two kinds of error must then be controlled: a Type-I error, with probability $\alpha$, in which a genuine axion signal is missed and the corresponding frequency is wrongly excluded, and a Type-II error, with probability $\beta$, in which a noise fluctuation exceeds the detection threshold and is flagged as a spurious axion candidate. This assignment is the reverse of the usual discovery convention, in which the null hypothesis is that only noise is present. It suits the scanning stage of a search, because most frequency steps contain no axion and are excluded at the target coupling, whereas flagged candidates are checked by rescans. The required signal-to-noise ratio (RSNR) is the smallest signal-to-noise ratio (SNR) for which both error probabilities are met. When many independent measurements are averaged at each frequency step, the test statistic is Gaussian and the signal power can be treated as fixed. The RSNR is then the sum of the two corresponding Gaussian quantiles, which equals $5.0$ both for the commonly adopted choice $\alpha=0.1$ with $\beta=10^{-4}$ and for $\alpha=0.05$ with $\beta=4\times10^{-4}$. This large-sample value, $\mathrm{RSNR}=5.0$, is routinely used in scan-rate estimates. When only a few independent measurements are available, a situation we refer to as the finite-sample regime, the test statistic has not reached its Gaussian limit, and the RSNR must be obtained from its full probability distribution for the chosen $\alpha$ and $\beta$.

Besides these finite-sample statistics, a second effect arises from the axion field itself. In the Standard Halo Model\,\cite{PhysRevD.99.023012}, the local axion dark-matter field is a superposition of many waves with different velocities and random phases\,\cite{PhysRevD.97.123006,Centers:2021aa,PhysRevD.105.035029,Yamada:2026aa}. Their interference keeps the field coherent only for a finite coherence time, roughly $10^{6}$ oscillation periods (about 1\,ms at 1\,GHz), after which its amplitude and phase change randomly. The axion-induced power therefore varies between independent coherence intervals. Within a single interval, it follows an exponential distribution and can, by chance, be much smaller than its mean. We refer to this fluctuating-power description as the stochastic axion signal. When many coherence intervals are averaged, these fluctuations average out. When only a few are averaged, a signal of the target strength has an appreciable probability of falling below the detection threshold, and a larger mean signal is needed to keep $\alpha$ fixed.

The importance of both effects depends on the readout scheme\,\cite{pgtg-3lhd}. Conventional cavity haloscopes use phase-preserving linear amplifiers, which measure both quadratures of the microwave field. Because the two quadratures are noncommuting observables, quantum mechanics requires such an amplifier to add noise. Together with the vacuum fluctuations of the field, the minimum noise is one photon per mode, twice the vacuum fluctuations. This standard quantum limit of linear amplification sets the noise floor of state-of-the-art haloscopes\,\cite{PhysRevLett.118.061302,PhysRevLett.133.051802,PhysRevX.14.031023,PhysRevLett.134.111002}. A single-microwave-photon detector instead counts photons and discards the phase, so it is not subject to this limit: with a sufficiently low dark-count rate, and at a temperature low enough to suppress thermal photons, its background can lie well below one photon per mode \,\cite{PhysRevD.88.035020}. Such detectors have recently been used in cavity haloscope searches\,\cite{PhysRevX.15.021031}.

A further advance concerns the cavity itself. For linear-amplifier readout, conventional estimates give a scan rate proportional to the cavity quality factor\,\cite{2020JCAP...03..066K,pgtg-3lhd,universe12040106}. Superconducting cavities with quality factors approaching or exceeding the axion quality factor are therefore being developed\,\cite{PhysRevApplied.17.L061005}.

Each of these advances raises the SNR obtained in a single measurement, so that a haloscope can reach its target coupling with only a few independent measurements per frequency step, which is precisely the regime in which the fixed $\mathrm{RSNR}=5.0$ fails. Related effects have been studied in low-frequency axion haloscopes based on nuclear magnetic resonance, where long coherence times limit the number of independent field measurements\,\cite{Lee:2022vvb,Xu:2023vfn,Gavilan-Martin:2025aa}, and for ultralight bosonic dark matter in general, where the sensitivity inferred from only a few independent realizations of the field has been shown to be overestimated\,\cite{Centers:2021aa}. The consequences for the scan rates of microwave cavity haloscopes, however, have not yet been examined.

The goal of this work is to provide this analysis. We calculate the RSNR for linear-amplifier and single-photon-detection (SPD) readouts directly from the full test-statistic distributions, without the large-sample Gaussian approximation and including the stochastic nature of the axion signal, and we optimize the scan rate over the antenna coupling and the number of averages. To separate the two effects described above, we compare three cases: the fixed $\mathrm{RSNR}=5.0$ (Case~1), finite-sample statistics with a fixed-power axion signal (Case~2), and finite-sample statistics with the stochastic axion signal (Case~3).

Our main results are as follows. First, at the same statistical criteria, the RSNR for both readouts is larger than the conventional value of 5.0 once only a few independent measurements are available. For linear-amplifier readout, the stochastic nature of the axion signal raises it further, above the value obtained for a fixed-power signal of the same mean power. For SPD readout, the random-phase interference between frequency components already produces the power fluctuations, so that Cases~2 and 3 nearly coincide. For a single independent measurement, the RSNR exceeds 5.0 by more than an order of magnitude for both readouts. Second, as a consequence, the scan rate departs from its conventional scaling: for linear-amplifier readout it no longer grows in proportion to the cavity quality factor but levels off, while for SPD readout the saturation level reached at high $Q_c$ is itself lowered. For both readouts, the optimal operating point shifts to strong overcoupling of the cavity antenna with a small but finite number of averages: about 7--14 effective averages for linear amplifiers and about 3--4 independent measurements for SPD. Third, for benchmark configurations modeled on the CAPP-12TB haloscope\,\cite{PhysRevX.14.031023}, the correction is negligible at the present cavity quality factor of $10^{5}$. For a cavity quality factor of $10^{7}$, however, it reduces the linear-amplifier scan rate by a factor of about 1.5--2 at the DFSZ coupling and by factors of about 5--10 at the KSVZ coupling. For SPD readout, it reduces the scan rate at the KSVZ coupling by about 16\% at 1.1\,GHz and about 52\% at 3\,GHz.

Section\,\ref{sec:formalism} describes the statistics of the axion field and defines the three cases. Sections\,\ref{sec:amplifier} and \ref{sec:photon_counting} treat the linear-amplifier and SPD readouts, respectively, Section\,\ref{sec:benchmark} applies the results to benchmark configurations, and Section\,\ref{sec:discussion} summarizes the results and discusses the scope of the analysis. Natural units, $\hbar=c=1$, are used throughout, and the symbols and abbreviations are summarized in Appendix\,A.

\section{Axion-field statistics and spectral-power fluctuations}
\label{sec:formalism}

This section establishes the property of the axion signal on which the rest of the paper is built: the axion-induced power in a frequency bin is not a fixed quantity but a random variable. In a single measurement its fluctuations are as large as its mean, and they decrease only as $1/\sqrt{N}$ when $N$ independent measurements are averaged. We first describe the axion field (Sec.\,\ref{subsec:field}), then derive the statistics of its spectral power (Sec.\,\ref{subsec:power}), and finally define the three cases that are compared throughout the paper (Sec.\,\ref{subsec:cases}).

\subsection{Axion-field model}
\label{subsec:field}

For a local dark-matter density $\rho_{\mathrm{DM}}\simeq0.45\,\mathrm{GeV/cm^{3}}$\,\cite{2010AA...523A..83S, localDM_Gaia, 10.1093/mnras/stae034, Lim_2025}, axions with mass $m_a=1\,\mu\mathrm{eV}$ would have a number density $\rho_{\mathrm{DM}}/m_a\simeq4.5\times10^{14}\,\mathrm{cm^{-3}}$ if they make up all of the dark matter. The correspondingly large occupation of phase-space modes permits a classical-field description. In the Standard Halo Model\,\cite{PhysRevD.99.023012}, which we assume throughout, the axion velocities follow a Maxwell--Boltzmann distribution in the Galactic rest frame, with a root-mean-square (rms) velocity of a few hundred kilometers per second, i.e., about $10^{-3}$ in natural units. The local axion field is therefore a superposition of many waves with different velocities and random phases,
\begin{equation}
a(\mathbf{x},t)
=
\mathrm{Re}\left[
\sum_{j} A_j e^{i(\mathbf{k}_{j}\cdot\mathbf{x}-\omega_j t+\phi_j)}
\right]\,,
\end{equation}
where $A_j$ is the amplitude and $\phi_j$ the random phase of mode $j$. For a mode with velocity $\mathbf{v}_j$, the wave vector and angular frequency are
\begin{equation}
\mathbf{k}_j=m_a\mathbf{v}_j\,,\qquad
\omega_j=m_a\sqrt{1+|\mathbf{v}_j|^2}
\simeq m_a+\frac{1}{2}m_a|\mathbf{v}_j|^2\,.
\end{equation}
Because the kinetic energies of the modes differ, their frequencies are spread over a fractional width of order $|\mathbf{v}|^2\sim10^{-6}$: the axion line has a quality factor $Q_a\sim10^{6}$. The waves therefore stay in step only for a coherence time $\tau_c\sim Q_a/\nu_a$, about 1\,ms at $\nu_a=1$\,GHz. Over longer times their relative phases drift, and the amplitude and phase of the total field change randomly.

The spectral shape of the axion signal, the axion lineshape, follows from the distribution of the kinetic energy in units of the rest-mass energy, $u=\omega/m_{a}-1$, as observed on Earth\,\cite{PhysRevD.42.3572}:
\begin{widetext}
\begin{equation}
D_{a}(u) = \frac{2}{v_{\mathrm{rms}}^{2}}\sqrt{\frac{3}{2\pi}}\frac{1}{z}\exp\left[-\frac{3}{2}\left(z^{2} + \frac{2u}{v_{\mathrm{rms}}^{2}} \right)\right]\sinh\left[3z\sqrt{\frac{2u}{v_{\mathrm{rms}}^{2}}}\right]\,.
\label{eq:D_a}
\end{equation}
\end{widetext}
Here $v_{\mathrm{rms}}\simeq9.0\times10^{-4}$ ($270\,\mathrm{km/s}$) is the rms velocity of the halo in the Galactic rest frame in units of the speed of light, and $z=v_{\mathrm{lab}}/v_{\mathrm{rms}}$ accounts for the motion of the laboratory, at $v_{\mathrm{lab}}\simeq7.7\times10^{-4}$ ($230\,\mathrm{km/s}$), relative to the halo. The orbital motion of the Earth changes $v_{\mathrm{lab}}$ by about $\pm5\times10^{-5}$ ($15\,\mathrm{km/s}$) over the year, and hence the width of the lineshape by a few percent. We neglect this annual modulation and use the time-averaged value $z=0.85$\,\cite{PhysRevD.42.3572}. We also neglect the truncation of the velocity distribution at the Galactic escape velocity, which affects only the far tail of the lineshape. The lineshape is normalized as $\int D_a(u)\,du=1$. As a function of frequency, we write it as $\mathcal{D}_a(\nu)\equiv D_a(\nu/\nu_a-1)$, with $\nu_a=m_a/2\pi$.

In the static magnetic field $\mathbf{B}$ of a haloscope, the axion--photon interaction
\begin{equation}
\mathcal{L}_{a\gamma\gamma}
=
g_{a\gamma\gamma}\,a\,\mathbf{E}\cdot\mathbf{B}\,,
\end{equation}
where $g_{a\gamma\gamma}$ is the axion--photon coupling constant and $\mathbf{E}$ is the electric field, converts the axion field into a microwave field proportional to $a(t)$. The detected signal therefore inherits the random amplitude and phase of the axion field, while its ensemble-averaged power spectrum is the axion lineshape filtered by the cavity response.

For numerical simulations, the field at the detector is represented by a finite set of $N_m$ modes with frequencies $\omega_j$\,\cite{PhysRevD.97.123006,PhysRevD.105.035029},
\begin{equation}
a(t) = \frac{a_0}{\sqrt{N_m}} \mathrm{Re}\left[
\sum_{j=1}^{N_m} \mathcal{R}_{j}\sqrt{D_a(u_j)}\, e^{-i(\omega_j t - \phi_j)}
\right]\,,
\label{eq:field_discrete}
\end{equation}
where $a_0$ is the field amplitude, the phases $\phi_j$ are uniformly distributed, and the amplitudes $\mathcal{R}_{j}$ follow a Rayleigh distribution\,\cite{PhysRevD.97.123006}. This choice is equivalent to drawing the complex amplitude of each mode from a two-dimensional normal distribution, which is the statistics of a virialized field.

\subsection{Spectral-power statistics}
\label{subsec:power}

A measurement resolves the spectrum only into frequency bins of finite width, and each bin collects many of the modes of Eq.\,\eqref{eq:field_discrete}. Their contributions add like steps of a two-dimensional random walk, with directions set by the random phases and lengths set by the random amplitudes. By the central limit theorem, the two quadratures of the resulting field in a bin, i.e., the real and imaginary parts $X_a$ and $Y_a$ of its complex amplitude, are independent zero-mean Gaussian variables with equal variance,
\begin{equation}
    X_{a} \sim \mathcal{N}\left(0,\sigma^2(\nu)\right),
    \qquad
    Y_{a} \sim \mathcal{N}\left(0,\sigma^2(\nu)\right)\,,
\end{equation}
where $\mathcal{N}(\mu,\sigma^{2})$ denotes a normal distribution with mean $\mu$ and variance $\sigma^{2}$. We choose $\sigma^2(\nu)=\mathcal{D}_a(\nu)/2$, so that the mean power follows the axion lineshape.

The axion-induced power in the bin, $P_a(\nu)=X_a^2(\nu)+Y_a^2(\nu)$, is therefore the sum of the squares of two Gaussian variables. It follows a scaled chi-square distribution with two degrees of freedom, which is simply an exponential distribution:
\begin{equation}
P_a(\nu) \sim \sigma^2(\nu)\chi^2_2\,,
\qquad
p(P_a)=\frac{1}{\langle P_a\rangle}\,e^{-P_a/\langle P_a\rangle}\,.
\end{equation}
Its mean is $\langle P_a\rangle=\mathcal{D}_a(\nu)$, and its standard deviation equals its mean, so a single measurement can return a signal much weaker than average: the probability that $P_a$ falls below a fraction $f$ of its mean is $1-e^{-f}\approx f$ for small $f$. For example, one measurement in ten yields less than about one tenth of the mean power. This simple property is the origin of the large required SNR found in Secs.\,\ref{sec:amplifier} and \ref{sec:photon_counting}.

\begin{figure}[h!]
\includegraphics[width=\linewidth]{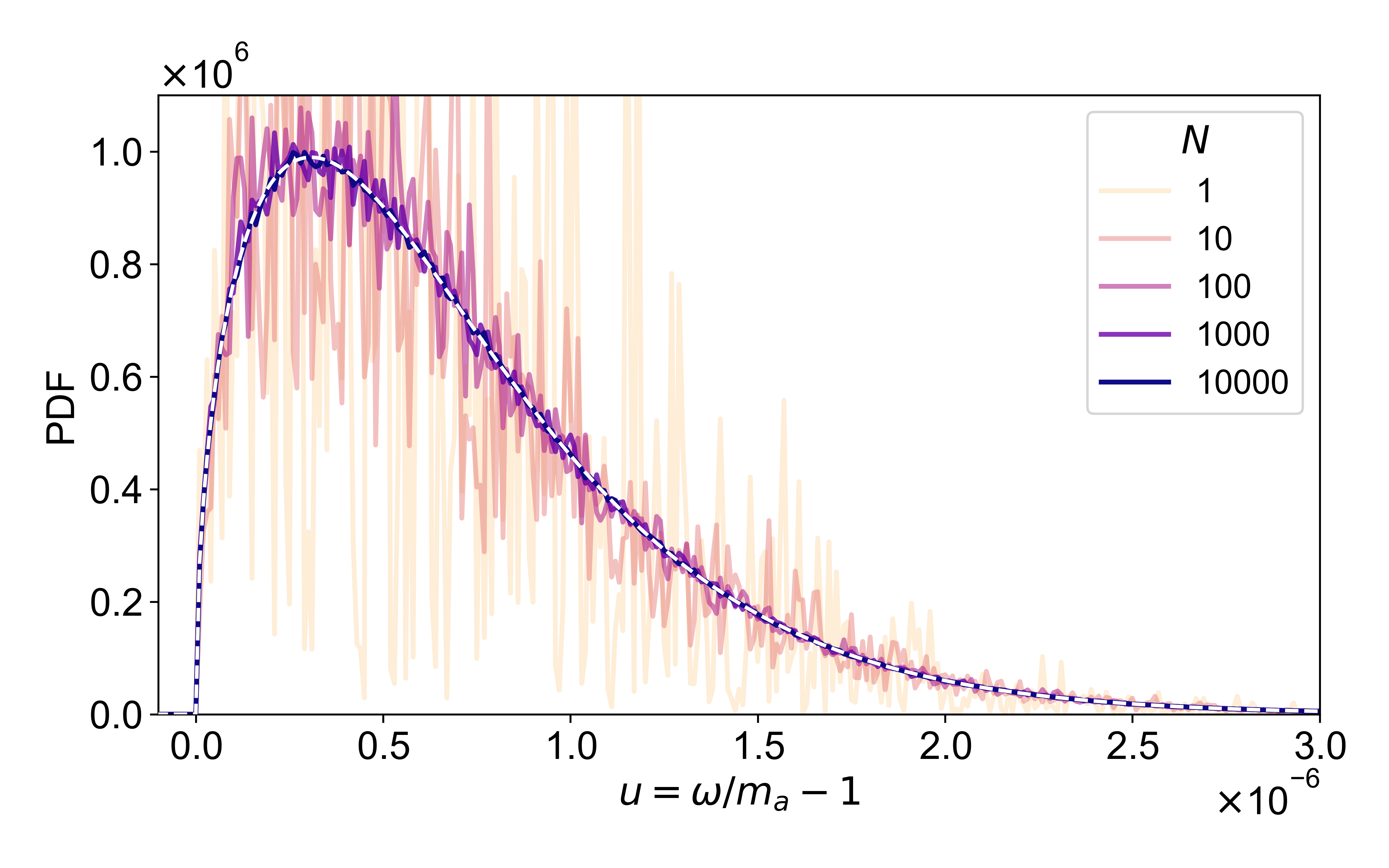}
\caption{Simulated axion power spectra for the numbers of averages $N$ indicated in the figure. Each spectrum is normalized to unit area. Fluctuations decrease with increasing $N$, and the spectra approach the ensemble-averaged Standard Halo Model lineshape (white dashed curve).}
    \label{fig:axion_average}
\end{figure}

The fluctuations are reduced by averaging. Measurements of the same frequency bin are statistically independent when they sample the field at times separated by more than the coherence time $\tau_c$. An observation of total duration $T$ thus provides at most $N\approx T/\tau_c$ independent measurements. The average of $N$ independent measurements,
\begin{equation}
P_{a,N}(\nu)
\equiv \frac{1}{N}\sum_{\ell=1}^{N} P_{a}^{(\ell)}(\nu)\,,
\end{equation}
where $P_{a}^{(\ell)}(\nu)$ is the power in the $\ell$-th measurement, follows a scaled chi-square distribution with $2N$ degrees of freedom,
\begin{equation}
P_{a,N}(\nu) \sim \frac{\sigma^2(\nu)}{N}\chi^2_{2N}\,,
\end{equation}
with
\begin{equation}
\langle P_{a,N}(\nu) \rangle = \mathcal{D}_a(\nu)\,,
\qquad
\mathrm{Var}\!\left[P_{a,N}(\nu)\right]
= \frac{\mathcal{D}_a^2(\nu)}{N}\,.
\end{equation}
The relative fluctuation of the averaged power is thus $1/\sqrt{N}$. Figure\,\ref{fig:axion_average} illustrates this behavior with simulated axion power spectra for $N=1$ to $10^{4}$: the spectra fluctuate strongly for small $N$ and approach the smooth lineshape as $N$ increases.

\subsection{Signal definition and the three cases compared}
\label{subsec:cases}

The mean signal power collected in a frequency bin of width $\Delta\nu$ centered at $\nu$ is
\begin{equation}
    S(\nu;\nu_{a}) \equiv P_{\mathrm{sig}}\int^{\nu+\Delta\nu/2}_{\nu-\Delta\nu/2}\mathcal{D}_a(\nu')\,\mathcal{L}_c(\nu')\,\frac{d\nu'}{C_w}\,,
\label{eq:sig_power_lin}
\end{equation}
where $P_{\mathrm{sig}}$ is the total axion-induced power delivered by the cavity. It depends on the axion--photon coupling and the dark-matter density, as well as on the axion quality factor $Q_a$ and on experimental parameters such as the loaded cavity quality factor $Q_L$ (Sec.\,\ref{subsec:horizontal}). The cavity power response $\mathcal{L}_c(\nu)=[1+4Q_L^2(\nu/\nu_c-1)^2]^{-1}$ is centered at the cavity resonance frequency $\nu_c$, and $C_w=\int\mathcal{D}_a(\nu)\,\mathcal{L}_c(\nu)\,d\nu$ normalizes the integrand. For $Q_L\ll Q_a$, $\mathcal{L}_c\approx1$ across the axion line, and Eq.\,\eqref{eq:sig_power_lin} reduces to $P_{\mathrm{sig}}\int\mathcal{D}_a(\nu')\,d\nu'/\nu_a$.

Conventional sensitivity estimates use only this mean power. To separate the different ways in which the conventional treatment can fail, we compare three cases, summarized in Table\,\ref{tab:cases}. All three have the same mean signal power, Eq.\,\eqref{eq:sig_power_lin}. Cases 1 and 2 differ in how the required SNR is determined, whereas Cases 2 and 3 differ in whether the axion-induced bin power fluctuates.

\begin{table}[h!]
    \centering
    \renewcommand{\arraystretch}{1.4}
    \begin{tabular}{c c c c}
        \hline\hline
        Case & \shortstack{Required\\SNR} & \shortstack{Axion-induced\\power} & \shortstack{Effect\\isolated} \\[2pt]
        \hline
        1 & Fixed at 5.0 & Fixed at mean & None (benchmark) \\[4pt]
        2 & \shortstack{From full\\distribution} & Fixed at mean & \shortstack{Finite-sample\\statistics} \\[4pt]
        3 & \shortstack{From full\\distribution} & Fluctuating & \shortstack{Axion\\stochasticity} \\
        \hline\hline
    \end{tabular}
    \caption{The three cases compared in this work. ``Full distribution'' means that the required SNR is calculated from the finite-sample distributions of the test statistic, without the large-sample Gaussian approximation.}
    \label{tab:cases}
\end{table}

Case~1 is the conventional prescription: the required SNR is set to its large-sample value of 5.0, regardless of the number of averages. It is the benchmark against which the other two cases are assessed and is made quantitative in Sec.\,\ref{subsec:linamp_RSNR}.

Case~2, the deterministic-signal approximation, fixes the axion-induced power in each frequency bin at its mean and retains only a random phase at each frequency:
\begin{equation}
X_a(\nu)+iY_a(\nu)=\sqrt{\langle P_a(\nu)\rangle}\,e^{i\phi(\nu)}\,,
\label{eq:case2_fixed_bin_power}
\end{equation}
where the phase $\phi(\nu)$ is uniformly distributed between 0 and $2\pi$. The bin power is then $\langle P_a(\nu)\rangle$ in every measurement. This is the fixed-power signal model implicit in conventional analyses, but here the required SNR is calculated from the full finite-sample distributions. Comparing Case~2 with Case~1 therefore isolates the effect of finite-sample statistics alone.

Case~3, the stochastic axion, uses the full description of Secs.\,\ref{subsec:field} and \ref{subsec:power}, in which the bin power fluctuates according to the exponential distribution derived above. Comparing Case~3 with Case~2 isolates the additional effect of the axion-power fluctuations.

The difference between Cases~2 and 3 is large for the linear-amplifier readout of Sec.\,\ref{sec:amplifier}, which resolves the signal in frequency. A single-photon detector, discussed in Sec.\,\ref{sec:photon_counting}, instead integrates the total power over a bandwidth much wider than the axion line. Its count fluctuates through the time-domain interference between many frequency components, and the random phases of these components alone produce the power fluctuations, even if their amplitudes are held fixed. For this readout, fixing the bin power at its mean or letting it fluctuate therefore gives nearly the same count statistics.

In both readouts, the cavity output is assumed to pass through a circulator terminated by a matched $50\,\Omega$ load before reaching the readout device. This suppresses back action from the readout and reflections caused by impedance mismatch, so that, for a lossless and perfectly matched circulator, the noise delivered to the detector has a flat spectrum over the relevant bandwidth.

\section{Linear-amplifier readout}
\label{sec:amplifier}
We first consider a linear-amplifier readout, with the output field analyzed in the frequency domain. The noise model and the spectral analysis are described below, followed by the distributions of the test statistic, the RSNR, and the optimization of the scan rate.

For each frequency bin, the two measured quadratures are written as the sum of measurement noise, $(X_n,Y_n)$, and the axion-induced signal, $(X_a,Y_a)$:
\begin{equation}
    X = X_n + X_a, \qquad Y = Y_n + Y_a\,.
\end{equation}
 The measurement noise, including thermal noise from the cavity and circulator and added noise from the readout chain, is taken to have a flat spectrum over the relevant bandwidth\,\cite{universe12040106}. The two noise quadratures are modeled as independent zero-mean Gaussian random variables.
We denote the mean noise power in each frequency bin by $B_{n}=k_{B}T_{\mathrm{sys}}\Delta\nu$, where $T_{\mathrm{sys}}$ is the system noise temperature and $\Delta\nu$ is the resolution bandwidth (RBW).

\subsection{Spectral analysis and horizontal combination}
\label{subsec:horizontal}

 In this subsection, the spectral resolution and the combination of neighboring bins are specified. These two choices set the quantities that control the averaging below: the RBW ratio $r$ and the effective number of averages $N_{\mathrm{eff}}$. The axion-induced power is spread over frequency according to the response shape, i.e., the product of the axion lineshape and the cavity response. The cavity response is set by the loaded quality factor $Q_L=Q_c/(1+\kappa)$, where $Q_c$ is the unloaded quality factor and $\kappa$ is the antenna coupling. We denote the full width at half maximum of the response shape by $\Delta\nu_{\mathrm{sig}}(Q_L)$. It reduces to the axion linewidth $\nu_a/Q_a$ for $Q_L\ll Q_a$ and to the cavity linewidth $\nu_c/Q_L$ for $Q_L\gg Q_a$. The RBW is compared with this width through the ratio
\begin{equation}
    r \;\equiv\; \frac{\Delta\nu}{\Delta\nu_{\mathrm{sig}}(Q_{L})}\,.
    \label{eq:rho_def}
\end{equation}
When the RBW is smaller than this width ($r<1$), the axion-induced power spans several frequency bins, and a single bin contains only part of it. Combining neighboring bins with weights matched to the expected shape recovers the remaining power and improves the signal-to-noise ratio, so we perform such a ``horizontal combination'' throughout the linear-amplifier analysis below. The procedure is also referred to as optimal filtering\,\cite{Deniz_prl_2021}, and the weights are obtained from the axion lineshape and the cavity response\,\cite{PhysRevD.96.123008}, as given explicitly in Eq.\,\eqref{eq:weights}. We denote the resulting effective number of averages by $N_{\mathrm{eff}}$, which characterizes horizontal averaging across frequency bins within a single spectrum and is defined in Sec.\,\ref{subsec:linamp_stats}.

Two limits of Eq.\,\eqref{eq:rho_def} are relevant in the following. For $r\ll1$ the response shape is finely resolved, many bins contribute, and $N_{\mathrm{eff}}\propto1/r$. For $r\gtrsim1$ the signal falls within a single resolution element, so no horizontal combination is performed and $N_{\mathrm{eff}}\to1$.

Two points should be noted about $N_{\mathrm{eff}}$. Because the weights are unequal, it is in general not an integer, and it is bounded from below by unity. In addition, representing the weighted sum by this single effective number is an approximation: unequal weights retain shape information that is not fixed by $N_{\mathrm{eff}}$ alone.

In addition to the horizontal combination, averaging over $N_{\mathrm{rec.}}$ independent spectra, each obtained from a separate record of the time series, provides vertical averaging. The calculations below take $N_{\mathrm{rec.}}=1$, corresponding to a single Fourier transform of the full time series.

\subsection{Test-statistic distributions}
\label{subsec:linamp_stats}

We now derive how the measured power is distributed with and without an axion signal. These distributions are needed because a candidate is identified by comparing a single number extracted from the spectrum, the test statistic, with a threshold, and the probabilities of the two possible decision errors follow from the distribution of that number. We proceed in three steps: we combine the frequency bins into the test statistic, define its SNR, and give the power distribution in each bin for Cases 2 and 3. The distributions are then used in Sec.\,\ref{subsec:linamp_RSNR} to calculate the required SNR.

\textit{Combining the bins.} Because the signal is spread over several bins, each bin receives a weight equal to the share of the signal expected in it. The weight of the bin centered at $\nu_{i}$ is the response shape integrated over that bin,
\begin{equation}
    w_{i} \;=\; \frac{1}{C_w}
    \int_{\nu_{i}-\Delta\nu/2}^{\nu_{i}+\Delta\nu/2}
    \mathcal{D}_{a}(\nu)\,\mathcal{L}_{c}(\nu)\,d\nu\,,
    \label{eq:weights}
\end{equation}
where $\mathcal{L}_{c}$ and $C_w$ are those of Eq.\,\eqref{eq:sig_power_lin}, so that $\sum_{i}w_{i}=1$.
The mean axion power in bin $i$ is then $S_{i}=P_{\mathrm{sig}}w_{i}$, where $P_{\mathrm{sig}}$ is the total axion-induced cavity power introduced in Sec.\,\ref{subsec:cases}. The total signal strength is measured relative to the mean noise power in one bin,
\begin{equation}
    \mathcal{A}\;\equiv\;\frac{P_{\mathrm{sig}}}{B_{n}}\,.
    \label{eq:snr1}
\end{equation}
This ratio does not depend on how the signal is distributed over the bins. It equals the SNR that would be reached if all of the axion-induced power fell within one bin. The SNR of an individual bin in one spectrum is $\mathcal{A}w_{i}$.

The bin powers $P_{i}=X_{i}^{2}+Y_{i}^{2}$ are taken to be mutually independent, and the test statistic is their weighted sum,
\begin{equation}
    Z \;=\; \frac{\sum_{i} w_{i} P_{i}}{\sqrt{\sum_{i} w_{i}^{2}}}\,,
    \label{eq:horizontal_statistic}
\end{equation}
where the denominator is chosen so that, for noise alone in a single spectrum, the standard deviation of $Z$ is $\mathrm{Std}[Z]=B_{n}$, regardless of how many bins are combined.

\textit{Defining the SNR.} The SNR of the test statistic is the mean excess of $Z$ produced by the signal, in units of the noise-only standard deviation,
\begin{equation}
    \mathrm{SNR}
    \;\equiv\;
    \frac{\langle Z\rangle_{\mathrm{sig}}-\langle Z\rangle_{\mathrm{noise}}}
         {\mathrm{Std}\left[Z\right]_{\mathrm{noise}}}
    \;=\;
    \mathcal{A}\sqrt{\textstyle\sum_{i} w_{i}^{2}}\,.
    \label{eq:snr_combined}
\end{equation}
This definition involves only the mean signal power, so that a given SNR corresponds to the same signal in all three cases. The cases differ in how large an SNR is required, not in how the SNR is defined.
With the effective number of averages $N_{\mathrm{eff}}\equiv(\sum_{i}w_{i})^{2}/\sum_{i}w_{i}^{2}=(\sum_{i}w_{i}^{2})^{-1}\ge1$, the standard effective sample size of a weighted mean, Eq.\,\eqref{eq:snr_combined} becomes $\mathrm{SNR}=\mathcal{A}/\sqrt{N_{\mathrm{eff}}}$.
This value is smaller than $\mathcal{A}$, because the signal is spread over the bins, but it is never smaller than the SNR of the strongest bin, $\mathcal{A}\max\{w_{i}\}$. For example, $n$ equal weights give $N_{\mathrm{eff}}=n$, and the combination improves on a single bin by the factor $\sqrt{n}$ expected from averaging $n$ bins.

\textit{Power distribution in each bin.} In Case 1, $Z$ is taken to be Gaussian, as in the large-sample limit, so that the RSNR is fixed at 5.0. This case serves as the reference for Cases 2 and 3, for which the bin-power distributions are given below.

In Case 2 (the deterministic approximation), the axion contributes a fixed power with an unknown phase. This shifts the mean of the two Gaussian quadratures without changing their widths, and the bin power follows a noncentral chi-square distribution:
\begin{equation}
    P_{i}\;\sim\;\frac{B_{n}}{2N_{\mathrm{rec.}}}\,\chi_{2N_{\mathrm{rec.}}}^{\prime2}\!\left(2\,\mathcal{A}w_{i}N_{\mathrm{rec.}}\right)\,.
    \label{eq:pdf_nonstochastic}
\end{equation}
In Case 3 (the stochastic axion), the axion quadratures are themselves zero-mean Gaussian variables (Sec.\,\ref{subsec:power}). They add to the noise quadratures to give zero-mean Gaussian variables of larger variance, so the signal rescales the noise-only distribution:
\begin{equation}
    P_{i}\;\sim\;\frac{B_{n}}{2N_{\mathrm{rec.}}}\left(1+\mathcal{A}w_{i}\right)\chi^{2}_{2N_{\mathrm{rec.}}}\,.
    \label{eq:pdf_stochastic}
\end{equation}
Setting $\mathcal{A}=0$ in either expression gives the noise-only distribution, $P_{i}\sim(B_{n}/2N_{\mathrm{rec.}})\chi^{2}_{2N_{\mathrm{rec.}}}$. Equations\,\eqref{eq:pdf_nonstochastic} and \eqref{eq:pdf_stochastic} are written for a general number of records, although the calculations below take $N_{\mathrm{rec.}}=1$, as stated in Sec.\,\ref{subsec:horizontal}.

The two distributions have the same mean, $B_{n}+S_{i}$, but the variance in Case 3, $(B_{n}^{2}/N_{\mathrm{rec.}})(1+\mathcal{A}w_{i})^{2}$, always exceeds that in Case 2, $(B_{n}^{2}/N_{\mathrm{rec.}})(1+2\mathcal{A}w_{i})$, by $S_{i}^{2}/N_{\mathrm{rec.}}$, which originates from the stochasticity of the axion field. For few records, this additional variance cannot be neglected at the detection threshold, and it makes a stochastic signal harder to detect than a fixed signal of the same mean power.

\subsection{Required SNR}
\label{subsec:linamp_RSNR}

We now determine how strong the axion signal must be for a search to meet its detection criteria. A frequency bin is flagged as a candidate only if its combined statistic $Z$ exceeds a threshold $Z_{\mathrm{cut}}$. The threshold is chosen so that noise alone exceeds it only in a small fraction $\beta$ of the measurements, e.g., $10^{-4}$, and the signal has to exceed it in all but a fraction $\alpha$, e.g., 0.1. The SNR at which both requirements are met is the RSNR. We calculate it for the three cases of Sec.\,\ref{subsec:cases}. In Cases 1 and 2, the axion-induced power is taken as fixed, as in conventional haloscope analyses. For Case 1, we use the large-sample value $\mathrm{RSNR}=5.0$, and for Case 2, we calculate the RSNR from the finite-sample distributions of $Z$. In Case 3, the realistic case, we also include the stochastic fluctuations of the axion-induced power.

\begin{figure}[h!]
    \centering
    \includegraphics[width=\linewidth]{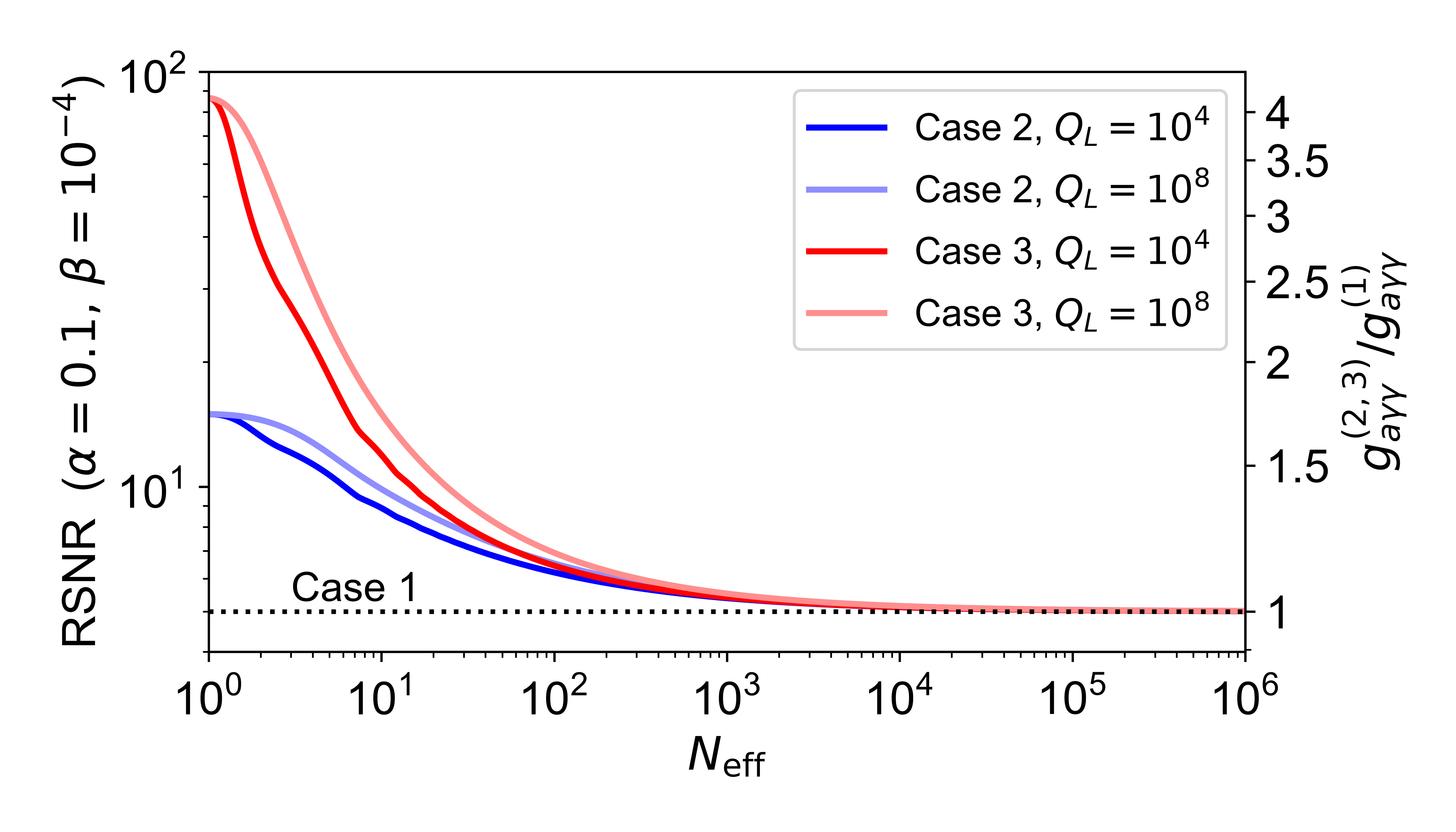}
    \caption{Required SNR (RSNR) for $(\alpha,\beta)=(0.1,10^{-4})$ as a function of the effective number of averages $N_{\mathrm{eff}}$ after horizontal combination. Case 1, the fixed-$\mathrm{RSNR}=5.0$ prescription, is plotted as the dotted line, and Case 2 (the deterministic approximation) and Case 3 (the stochastic axion) as blue and red curves, respectively. Dark and light shades correspond to $Q_{L}=10^{4}$ and $10^{8}$. The right axis shows the coupling overestimation factor of Eq.\,\eqref{eq:overestimation}. }
    \label{fig:Target SNR change}
\end{figure}

\textit{Threshold and required SNR.} Following the hypothesis assignment of the Introduction, the signal-present hypothesis $H_0$ is the null and the noise-only hypothesis $H_1$ is the alternative. Missing a signal that is present is then a Type-I error, with probability $\alpha$, and flagging noise alone as a candidate is a Type-II error, with probability $\beta$. Under $H_1$, $Z$ is a weighted sum of noise-only bin powers, and its distribution is the same in Cases 2 and 3. With a signal present, $Z$ is a weighted sum of the noncentral chi-square variables of Eq.\,\eqref{eq:pdf_nonstochastic} in Case 2 (hypothesis $H_0^{(2)}$) and of the scaled chi-square variables of Eq.\,\eqref{eq:pdf_stochastic} in Case 3 (hypothesis $H_0^{(3)}$). For Cases 2 and 3 ($k=2,3$), the two unknowns, the RSNR and the threshold $Z_{\mathrm{cut}}$, follow from the two conditions
\begin{equation}
\begin{aligned}
    &\alpha = \int_{0}^{Z_{\mathrm{cut}}}\mathrm{PDF}(x;H_0^{(k)})\,dx\,,\\
    &\beta = \int_{Z_{\mathrm{cut}}}^{\infty}\mathrm{PDF}(x;H_{1})\,dx\,.
    \label{eq:_RSNR cutoff}
\end{aligned}
\end{equation}
Here PDF denotes the probability density function. The second condition contains only the noise-only distribution, so we solve it first for $Z_{\mathrm{cut}}$, which is then the same in Cases 2 and 3. For given $(Q_L,r)$, the weights $\{w_i\}$ follow from Eq.\,\eqref{eq:weights}, and $\mathcal{A}$ is related to the SNR through Eq.\,\eqref{eq:snr_combined}. The RSNR is then obtained from the first condition as the SNR at which only a fraction $\alpha$ of the signal-present distribution lies below $Z_{\mathrm{cut}}$. We evaluate both integrals numerically\,\cite{Imhof1961,LugannaniRice1980}. The resulting RSNR is shown as a function of $N_{\mathrm{eff}}$ in Fig.\,\ref{fig:Target SNR change}.

\textit{Behavior of the RSNR.} The RSNR exceeds 5.0 for two reasons. First, under $H_1$ the high-$Z$ tail of the distribution of $Z$ decays more slowly than that of its Gaussian approximation. The threshold required for a Type-II error probability $\beta$ therefore lies above the Gaussian value assumed in Case~1, and in both Cases 2 and 3 a larger signal is needed to keep the Type-I error probability at $\alpha$. Second, in Case~3 the fluctuations of the axion-induced power broaden the signal-present distribution, so the RSNR rises further above that of Case~2. Both the slowly decaying noise tail and the broadening by the axion-power fluctuations are largest at $N_{\mathrm{eff}}=1$, where the RSNR is about 15 in Case 2 and about 86 in Case 3, the gap coming from the second effect. As more bins are combined (larger $N_{\mathrm{eff}}$), both effects become less important, because by the central limit theorem the distributions of $Z$ then approach Gaussian ones.

The RSNR also depends on $Q_L$ at fixed $N_{\mathrm{eff}}$, because the weight profile $\{w_{i}\}$, and hence the distribution of $Z$ under $H_0^{(k)}$, changes with $Q_{L}$. Curves with the same $N_{\mathrm{eff}}$ but different $Q_{L}$ therefore do not coincide (dark and light solid lines in Fig.\,\ref{fig:Target SNR change}). This $Q_{L}$ dependence disappears at both ends of the $N_{\mathrm{eff}}$ range. As $N_{\mathrm{eff}}\to1$, a single bin dominates, the weight shape drops out, and all curves merge. For $N_{\mathrm{eff}}\gg10^{4}$, the central limit theorem applies, and all curves approach $\mathrm{RSNR}=5.0$.

\textit{Consequence for the coupling reach.} Because $\mathrm{SNR}\propto g_{a\gamma\gamma}^{2}$, a larger RSNR means that a measurement can exclude only larger couplings. We denote by $g_{a\gamma\gamma}^{(i)}$ the smallest coupling that meets the detection criteria in Case~$i$. Relative to Case 1, this coupling is larger by the factor
\begin{equation}
\frac{g_{a\gamma\gamma}^{(2,3)}}{g_{a\gamma\gamma}^{(1)}}=\sqrt{\frac{\mathrm{RSNR}_{\mathrm{Case\,2,3}}}{5.0}}\,,
\label{eq:overestimation}
\end{equation}
which is shown on the right axis of Fig.\,\ref{fig:Target SNR change}. This ratio is not a coupling that the experiment has to reach, because the axion coupling is unknown. It is the factor by which the sensitivity is overestimated when the fixed $\mathrm{RSNR}=5.0$ of Case~1 is used, and we therefore call it the coupling overestimation factor.

Finally, with a rescan protocol, in which only frequencies flagged as candidates are re-measured, detection becomes a two-stage, data-dependent procedure whose error probabilities differ from $(\alpha,\beta)$. We do not include such a protocol in the present analysis.

\subsection{Revised scan rate}
\label{subsec:linamp_scanrate}
Because the RSNR depends on $N_{\mathrm{eff}}$ and $Q_L$, and $\kappa$ sets $Q_L$ while the RBW sets $N_{\mathrm{eff}}$ (Sec.\,\ref{subsec:horizontal}), the antenna coupling and the RBW at which the scan rate is maximal differ from those of the conventional optimization, in which the RSNR is fixed.
We first write the scan rate, then recover the conventional large-sample result as a reference, and finally show how the optimum changes in the high-$Q_c$ regime and present the numerical optimization. In short, at low $Q_c$ the conventional optimum is recovered, whereas at high $Q_c$ the scan rate stops growing with $Q_c$ and saturates.

\textit{Scan rate.} The scan rate, the ratio of the frequency tuning step $\Delta\nu_{\mathrm{tune}}$ to the dwell time per step $\Delta t$, is the relevant figure of merit for a haloscope search. The dwell time is the time required to probe a fixed target coupling under prescribed detection criteria. The scan rate of a cavity haloscope can be written as\,\cite{2020JCAP...03..066K,pgtg-3lhd,universe12040106}
\begin{equation}
  \frac{d\nu}{dt}=\frac{\Delta\nu_{\mathrm{tune}}}{\Delta t} \;\propto\;
  \left(\frac{\kappa}{1+\kappa}\right)^2\frac{g_{a\gamma\gamma}^{4}}{\mathrm{RSNR}^{2}}
  \frac{Q_{\mathrm{eff}}}{\Delta\nu_{\mathrm{sig}}}\,,
  \label{eq:scanrate}
\end{equation}
where $Q_{\mathrm{eff}}\equiv(1/Q_L+1/Q_a)^{-1}$ is the effective quality factor and $\kappa/(1+\kappa)$ is the extraction factor, the fraction of the axion-induced cavity power coupled out through the antenna.
At fixed $\kappa$, the factor $Q_{\mathrm{eff}}/\Delta\nu_{\mathrm{sig}}$ is proportional to $Q_cQ_a$ in both the $Q_c\ll Q_a$ and $Q_c\gg Q_a$ limits. With the RSNR fixed at its large-sample value of 5.0, the scan rate is therefore proportional to $Q_c$\,\cite{2020JCAP...03..066K}. Because the RSNR is not fixed (Fig.\,\ref{fig:Target SNR change}), this scaling is modified.

To make the dependence on $\kappa$ and $N_{\mathrm{eff}}$ explicit, we write the two factors separately. The tuning step is taken as
\begin{equation}
    \Delta\nu_{\mathrm{tune}} \equiv \frac{1}{F}\frac{\nu_{c}}{Q_{\mathrm{eff}}}\,,
    \label{eq:tune_step}
\end{equation}
with $F$ a dimensionless overlap factor, typically chosen as $F \gtrsim 2$\,\cite{PhysRevD.96.123008}.
We keep $F$ fixed in all scan-rate comparisons below, so the relative optimization is independent of $F$.
With the RBW ratio $r$ defined in Eq.\,\eqref{eq:rho_def}, the dwell time is
\begin{equation}
    \Delta t = \frac{1}{\Delta\nu} = \frac{1}{r\,\Delta\nu_{\mathrm{sig}}}\,,
    \label{eq:dwell_horizontal}
\end{equation}
so that a shorter dwell time corresponds to a larger $r$ and therefore to a smaller $N_{\mathrm{eff}}$.

If the dwell time is chosen so that the target coupling is reached exactly at $\mathrm{SNR}=\mathrm{RSNR}$, we obtain (Appendix\,B)
\begin{equation}
    \frac{d\nu}{dt}=\frac{\Delta\nu_{\mathrm{tune}}}{\Delta t} \;\propto\;
    \frac{\kappa}{1+\kappa}\,
    \frac{1}{\mathrm{RSNR}(N_{\mathrm{eff}};Q_{L})\,\sqrt{N_{\mathrm{eff}}}}\,.
    \label{eq:scanrate_opt}
\end{equation}
The antenna coupling and the resolution bandwidth must therefore be chosen together. Increasing $\kappa$ lowers the loaded quality factor, $Q_L=Q_c/(1+\kappa)$, and changes both the signal power and the response width. Increasing $r$ shortens the dwell time but reduces $N_{\mathrm{eff}}$, and the required SNR is then higher. Both choices are subject to the target-sensitivity condition: at a fixed target coupling, the achieved SNR must reach the RSNR for the chosen $(\kappa,r)$. For a given $\kappa$, this condition fixes $r$, so the optimization is effectively over $\kappa$ alone. The optimum is the pair $(\kappa,r)$ with the highest scan rate among those that satisfy the condition.

\textit{Large-sample reference.} As a reference, we consider the conventional regime, in which the SNR per frequency bin is low and many bins have to be combined, $N_{\mathrm{eff}}\gg1$, to reach the target coupling, typically that of a QCD axion model. This is the usual case $Q_c\ll Q_a$, in which the cavity bandwidth is much broader than the axion bandwidth.
Here $\mathrm{RSNR}\to5.0$, independent of both $N_{\mathrm{eff}}$ and $Q_L$. The signal bandwidth is set by the axion linewidth, $\Delta\nu_{\mathrm{sig}}\propto Q_a^{-1}$, and the SNR scales as\,\cite{2020JCAP...03..066K}
\begin{equation}
    \mathrm{SNR}
    \propto
    \frac{\kappa}{(1+\kappa)^2}Q_cQ_a\sqrt{N_{\mathrm{eff}}}\,.
\end{equation}
With these relations, Eq.\,\eqref{eq:scanrate_opt} reduces to the fixed-RSNR scaling (see, e.g., Ref.\,\cite{universe12040106})
\begin{equation}
    \frac{\Delta\nu_{\mathrm{tune}}}{\Delta t}
    \propto
    \frac{\kappa^2}{(1+\kappa)^3}Q_cQ_a\,,
\end{equation}
which is maximal at the overcoupled value $\kappa=2$\,\cite{ALKENANY201711} and increases linearly with $Q_c$.

\textit{High-$Q_c$ regime.} When $Q_c$ is increased at fixed $\kappa$ into the regime $Q_L\gg Q_a$, the signal bandwidth narrows, and less noise accompanies the signal. The SNR attainable at a given $N_{\mathrm{eff}}$ is therefore higher, and fewer averages can suffice to reach the target coupling. As $N_{\mathrm{eff}}$ decreases, however, the RSNR rises above 5.0, and more averaging is needed than in the fixed-RSNR estimate. Both effects have to be taken into account in choosing the operating point. Moreover, the RSNR depends on $Q_L$ as well as on $N_{\mathrm{eff}}$. Since $Q_L=Q_c/(1+\kappa)$ at fixed $Q_c$, a change of $\kappa$ changes both the RSNR and the extraction factor in Eq.\,\eqref{eq:scanrate_opt}.

\begin{figure}[h!]
  \centering
  \includegraphics[width=\linewidth]{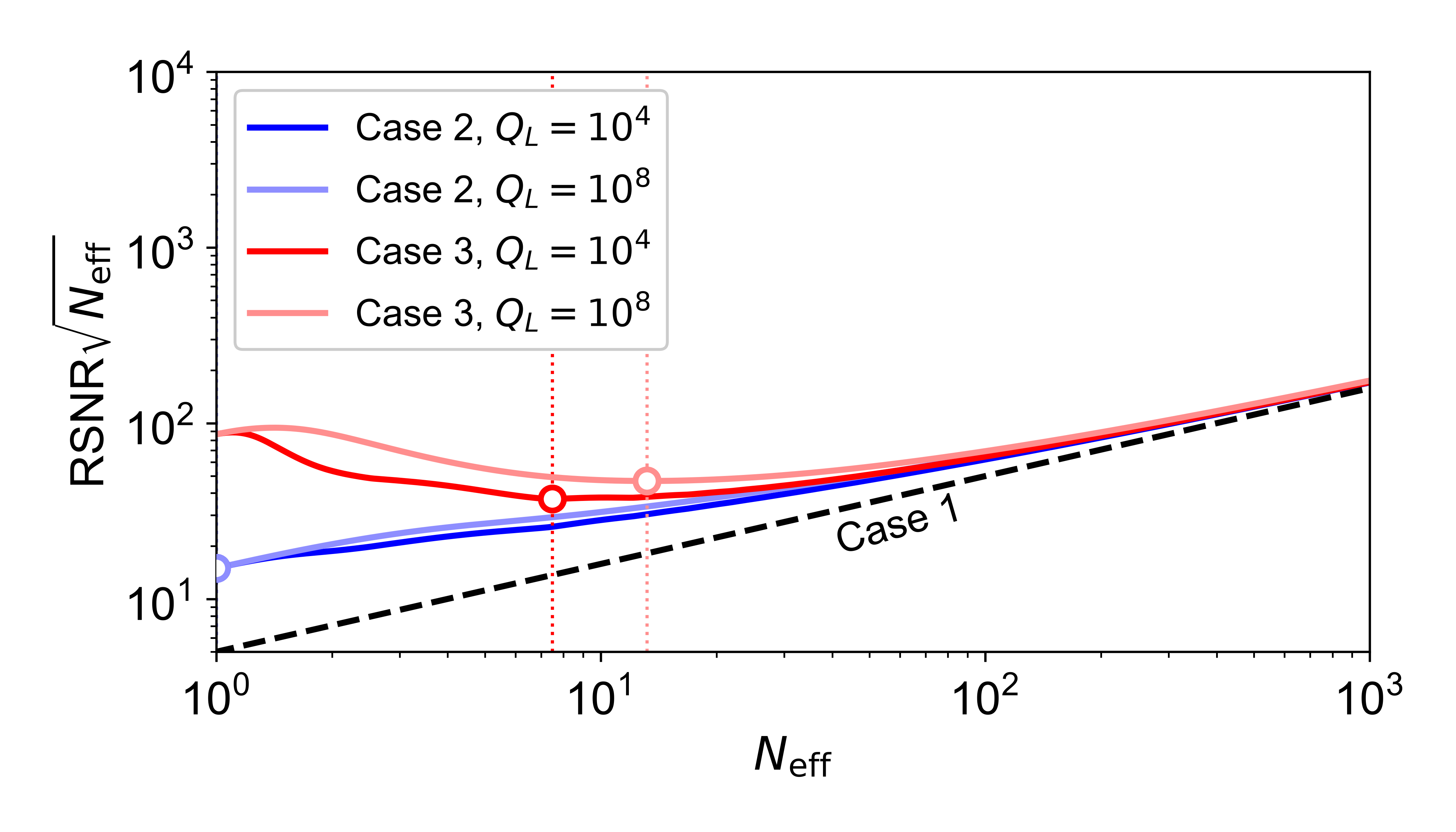}
  \caption{Numerically calculated statistical cost factor $\mathrm{RSNR}\sqrt{N_{\mathrm{eff}}}$ of Eq.\,\eqref{eq:scanrate_opt} for $(\alpha,\beta)=(0.1,10^{-4})$, with dark and light shades corresponding to $Q_{L}=10^{4}$ and $Q_{L}=10^{8}$. The minima are marked with open circles, and their positions with dotted vertical lines. The trivial Case-1 result, $5.0\sqrt{N_{\mathrm{eff}}}$, is shown as a black dashed line. For Case 2, the statistical cost factor is smallest at the boundary $N_{\mathrm{eff}}=1$ for both values of $Q_L$, whereas for Case 3 it has a minimum that moves from $N_{\mathrm{eff}}\approx7$ to $N_{\mathrm{eff}}\approx14$ as $Q_L$ increases. The horizontal axis is limited to $N_{\mathrm{eff}}\le10^{3}$, beyond which the curves of Cases 2 and 3 approach the Case 1 line, i.e., the result for the fixed $\mathrm{RSNR}=5.0$ conventionally assumed in haloscope analyses.}
  \label{fig:lin_amp_N_opt}
\end{figure}

The role of averaging is clearest in the large-$\kappa$ limit, in which the extraction factor in Eq.\,\eqref{eq:scanrate_opt} approaches unity. The scan rate then depends on the operating point only through the statistical cost factor $\mathrm{RSNR}(N_{\mathrm{eff}};Q_L)\sqrt{N_{\mathrm{eff}}}$, and a smaller cost factor corresponds to a higher scan rate. Because $N_{\mathrm{eff}}$ is linked to $Q_L$ through the target-sensitivity condition, a choice of $Q_L$ amounts to a choice of $N_{\mathrm{eff}}$. This factor is plotted for the three cases in Fig.\,\ref{fig:lin_amp_N_opt}. In Case 1, it is simply $5.0\sqrt{N_{\mathrm{eff}}}$ and is smallest at $N_{\mathrm{eff}}=1$. In Case 2, it is also smallest at this boundary. In Case 3, it instead has a minimum at $N_{\mathrm{eff}}\approx7$--14, because at small $N_{\mathrm{eff}}$ the RSNR grows faster than $1/\sqrt{N_{\mathrm{eff}}}$. The positions of these minima are the preferred values of $N_{\mathrm{eff}}$ in the strong-overcoupling limit. At finite $Q_c$, the operating point is obtained from the full optimization below.

\begin{figure}[h!]
  \centering
  \includegraphics[width=\linewidth]{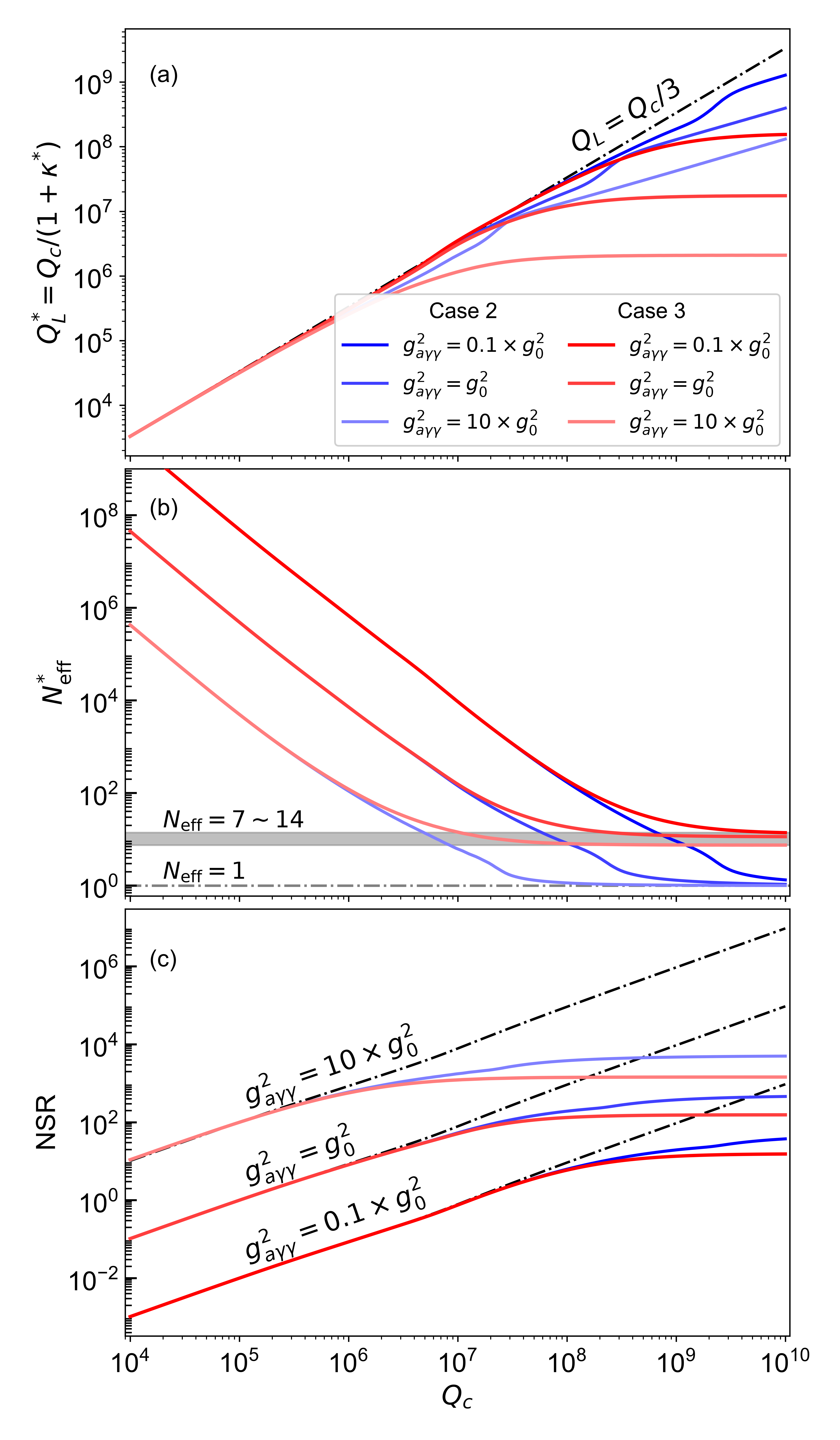}
\caption{Optimized loaded quality factor $Q_L^{*}$ (a), effective number of averages $N_{\mathrm{eff}}^{*}$ (b), and normalized scan rate (c) as functions of $Q_c$ after horizontal combination, obtained numerically. Case 1 is shown with black dash-dotted references: $Q_L=Q_c/3$ in (a), and the fixed-$\mathrm{RSNR}=5.0$ scaling in (c). Case 2 (the deterministic approximation) and Case 3 (the stochastic axion) are plotted as blue and red curves, respectively. Dark, medium, and light curves correspond to $g_{a\gamma\gamma}^2/g_0^2=0.1,1,$ and $10$, respectively. In (b), $N_{\mathrm{eff}}=1$ and $N_{\mathrm{eff}}\approx7$--14 are marked with the gray dashed line and the shaded band, respectively.}
    \label{fig:linamp_joint}
\end{figure}

\textit{Optimization.} We maximize Eq.\,\eqref{eq:scanrate_opt} numerically over $\kappa$ and $r$ (equivalently $N_{\mathrm{eff}}$, Sec.\,\ref{subsec:horizontal}) for each value of $Q_c$, using the RSNRs of Cases 2 and 3. The haloscope parameters are benchmarked to the CAPP-12TB system\,\cite{PhysRevX.14.031023}. For the baseline target coupling $g_{a\gamma\gamma}=g_0$, the reference configuration is $(Q_{c,0},N_{\mathrm{eff},0},\kappa_0)=(10^{5},3\times10^{5},2)$. For other target couplings, the reference number of effective averages is rescaled as $N_{\mathrm{eff},0}\propto g_{a\gamma\gamma}^{-4}$.\footnote{This follows from the conventional scaling of the measurement time, $\Delta t\propto g_{a\gamma\gamma}^{-4}$, because $N_{\mathrm{eff}}\propto1/r\propto\Delta t$ for $r\ll1$ [Eq.\,\eqref{eq:dwell_horizontal}].} We denote the optimized parameters by asterisks and define the normalized scan rate (NSR), evaluated at these parameters, as
\begin{equation}
\mathrm{NSR}\equiv
\frac{d\nu/dt(Q_c;g_{a\gamma\gamma})}
{d\nu/dt(Q_{c,0};g_{0})}\,.
\label{eq:norm_scan_rate}
\end{equation}
The NSR is thus the optimized scan rate at a given $Q_c$ and target coupling relative to that of the benchmark configuration.
The optimized loaded quality factor, effective number of averages, and NSR are plotted in Fig.\,\ref{fig:linamp_joint}.

At low $Q_c$, the required averaging is $N_{\mathrm{eff}}\gg10^4$, so the finite-sample corrections are negligible. In both Cases 2 and 3, the fixed-RSNR optimum of Case 1, $\kappa=2$, i.e., $Q_L=Q_c/3$, is recovered, and the scan rate grows linearly with $Q_c$.

As $Q_c$ increases, the optimal coupling becomes stronger, $\kappa>2$, and $N_{\mathrm{eff}}^{*}$ approaches the minima of Fig.\,\ref{fig:lin_amp_N_opt}: the boundary $N_{\mathrm{eff}}^{*}=1$ (gray dashed line) for Case 2 and the range 7--14 (gray shaded band) for Case 3 [Fig.\,\ref{fig:linamp_joint}(b)]. The positions of these minima depend on the statistical criteria $(\alpha,\beta)$. The scan rates then depart from the fixed-RSNR linear growth and eventually saturate [Fig.\,\ref{fig:linamp_joint}(c)].

The scan rate is set by two quantities, the tuning step and the dwell time, so its saturation [Fig.\,\ref{fig:linamp_joint}(c)] can be understood from the asymptotic behavior of both quantities at the optimum. In both Cases 2 and 3, $\kappa^*$ grows with $Q_c$, so the extraction factor approaches unity. The extracted signal power and the tuning step of Eq.\,\eqref{eq:tune_step} then depend on $Q_L^*$ through $Q_{\mathrm{eff}}$, but no longer on $Q_c$ directly.

In Case 2, the optimum remains at $N_{\mathrm{eff}}^*=1$, so the RSNR stays at its single-bin value of about 15, while $Q_L^*$ continues to increase. Once $Q_L^*\gg Q_a$, $Q_{\mathrm{eff}}\approx Q_a$, so the signal power and the tuning step become constant. The whole signal then lies within a single resolution element, and the noise accompanying it is set by the RBW rather than by the signal bandwidth. With a constant signal power and a constant RSNR, the RBW needed to reach the target coupling, and hence the dwell time, is also constant. Both the tuning step and the dwell time are then constant, so the scan rate saturates even though the signal bandwidth continues to narrow.

In Case 3, because of the axion-power fluctuations, a finite amount of averaging, $N_{\mathrm{eff}}^*\approx7$--14, is optimal instead, and $Q_L^*$ approaches a constant. The effective quality factor then becomes constant, and so do the tuning step and the signal bandwidth. With both $N_{\mathrm{eff}}^*$ and the signal bandwidth constant, the RBW, and hence the dwell time, is also constant. The scan rate therefore saturates, and both the optimal averaging and the saturation level are set by the fluctuations of the stochastic axion signal.

Overall, the results for Cases 2 and 3 both depart from the Case 1 reference because the threshold is calibrated with finite samples, and the difference between Cases 2 and 3 is due to the axion-power fluctuations alone.

\section{Single-photon detection readout}
\label{sec:photon_counting}
We now consider a single-photon-detection (SPD) readout, which counts photons from the cavity output instead of measuring field quadratures, so that the test statistic is a photon count. Previous analyses of photon-counting haloscopes model the axion-induced counts as Poisson distributed\,\cite{PhysRevD.88.035020,PhysRevX.15.021031}. The intensity fluctuations of the axion field instead make the count distribution super-Poissonian\,\cite{Bao2026}, and we include this effect below. We retain the notation of Sec.\,\ref{sec:formalism}: Case 1 is the fixed-$\mathrm{RSNR}=5.0$ prescription, Case 2 is the deterministic approximation, and Case 3 is the stochastic axion field. We first build the photon-count statistics, then compute the RSNR, and finally optimize the scan rate. For the SPD, Cases 2 and 3 give nearly the same count statistics, so we show Case 3 only.

The counting statistic is built from the mean axion and background photon numbers accumulated during the integration time $\tau_{\mathrm{int}}$,
\begin{equation}
    N_a = \Gamma_a \tau_{\mathrm{int}}\,,
    \qquad
    N_b = \Gamma_b \tau_{\mathrm{int}}\,,
\end{equation}
where $\Gamma_a$ and $\Gamma_b$ are the axion-induced and background photon count rates, respectively. The integration time consists of $N_s$ measurement samples, each of duration $1/\Delta\nu_D$ set by the detector bandwidth $\Delta\nu_D$, so that $\tau_{\mathrm{int}}=N_s/\Delta\nu_D$. In the scan-rate analysis, $\tau_{\mathrm{int}}$ is the dwell time per tuning step, $\Delta t=\tau_{\mathrm{int}}$. Unlike $N_{\mathrm{eff}}$ of Sec.\,\ref{subsec:horizontal}, which characterizes averaging across frequency bins, $N_s$ counts samples in time.

The detected axion photon rate is
\begin{equation}
    \Gamma_a = \eta \frac{P_\mathrm{sig}}{h\nu_a}\,,
\end{equation}
where $\eta$ is the total detection efficiency, set to unity for simplicity, and $P_\mathrm{sig}$ is the axion-induced signal power of Eq.\,\eqref{eq:sig_power_lin}.

The background rate $\Gamma_{b}$ includes thermal photons and dark counts,
\begin{equation}
    \Gamma_b = \Gamma_{\mathrm{dark}} + \Gamma_{\mathrm{th}}
             = \Gamma_{\mathrm{dark}} + n_{\mathrm{th}}(\nu_{c},T_{\mathrm{phys}})\,\Delta\nu_{D}\,,
\end{equation}
where $n_{\mathrm{th}}(\nu_{c},T_{\mathrm{phys}})$ is the photon occupation number at the cavity frequency $\nu_{c}$ and temperature $T_{\mathrm{phys}}$,
\begin{equation}
    n_{\mathrm{th}}(\nu_{c},T_{\mathrm{phys}}) = \frac{1}{\exp(\frac{h\nu_{c}} {k_{B}T_{\mathrm{phys}}})-1}\,.
\label{eq:nth}
\end{equation}
At $T_{\mathrm{phys}}=40\,\mathrm{mK}$, $n_{\mathrm{th}}\simeq0.43$, $2.8\times10^{-2}$, and $2.3\times10^{-4}$ at $\nu_c=1$, $3$, and $7\,\mathrm{GHz}$, respectively. At $10\,\mathrm{mK}$, even at $1\,\mathrm{GHz}$ the occupation falls to $8.3\times10^{-3}$.

\subsection{Photon-count statistics}
The count distribution is built in three steps: the background counts alone, the axion-induced intensity alone, and their combination in the detected modes.

\textit{Background counts.} In the absence of an axion signal, the detector records only background counts. The thermal intensity itself fluctuates because of thermal-photon bunching. We describe this by the normalized integrated thermal intensity $\Lambda_{\mathrm{th}}$, which for $N_s$ independent samples follows a Gamma distribution with shape parameter $N_s$ and scale parameter $1/N_s$, $\Lambda_{\mathrm{th}}\sim\mathrm{Gamma}(N_s,1/N_s)$. It has mean $1$ and variance $1/N_s$. For a fixed intensity, photons are detected independently at random times, so the number of counts recorded during $\tau_{\mathrm{int}}$ is Poisson distributed, with a mean set by the dark-count rate and that intensity. Conditioned on a realization $\lambda_{\mathrm{th}}$ of $\Lambda_{\mathrm{th}}$, the background-only count $n_0$ therefore follows
\begin{equation}
    n_0 \mid (\Lambda_{\mathrm{th}}=\lambda_{\mathrm{th}})
    \sim \mathrm{Poisson}\!\left(N_{\mathrm{dark}}+N_{\mathrm{th}}\lambda_{\mathrm{th}}\right)\,,
\end{equation}
where $N_{\mathrm{dark}}=\Gamma_{\mathrm{dark}}\tau_{\mathrm{int}}$ and $N_{\mathrm{th}}=\Gamma_{\mathrm{th}}\tau_{\mathrm{int}}$ are the mean dark and thermal counts accumulated during the integration time.
Averaging over $\Lambda_{\mathrm{th}}$ gives the unconditional mean and variance of the background count:
\begin{equation}
\begin{aligned}
    \langle n_0\rangle
    &=N_{\mathrm{dark}}+N_{\mathrm{th}}=N_b\,,\\
    \mathrm{Var}(n_0)
    &=N_{\mathrm{dark}}+N_{\mathrm{th}}
      +\frac{N_{\mathrm{th}}^2}{N_s}
      \equiv\sigma_b^2\,.
\end{aligned}
\end{equation}
The additional variance term $N_{\mathrm{th}}^2/N_s$ arises from thermal-intensity fluctuations, making the unconditional count distribution super-Poissonian.

The bunching term holds for a broadband thermal background with $N_s=\Delta\nu_D\tau_{\mathrm{int}}$ independent samples. Filtering by the readout chain or residual thermal excitation in the detector\,\cite{PhysRevApplied.21.014043,dbqj-qld5} may change this number of independent samples or add super-Poissonian dark counts. These detector-specific effects are not central to the axion-induced stochastic effect considered here, and we treat $N_{\mathrm{dark}}$ as a Poissonian background.

\textit{Axion-induced intensity.} We next model the axion-induced intensity alone, without thermal noise or detector shot noise. As discussed in Sec.\,\ref{subsec:cases}, a single-photon detector integrates the total power over a detector bandwidth much wider than the axion linewidth. The integrated intensity is therefore an interference sum over many unresolved spectral components with random phases, and it fluctuates in the same way as the thermal intensity above\,\cite{Bao2026}. We quantify this by the effective measurement number $M$ of the integrated axion-induced intensity $\Lambda_a$ over $N_s$ measurement samples, which represents the number of statistically independent measurements within these samples. When the integration time is short compared with the intensity correlation time, $M$ is close to unity. Longer integration includes more statistically independent measurements and increases $M$.

\begin{figure}[h!]
    \centering
    \includegraphics[width=\linewidth]{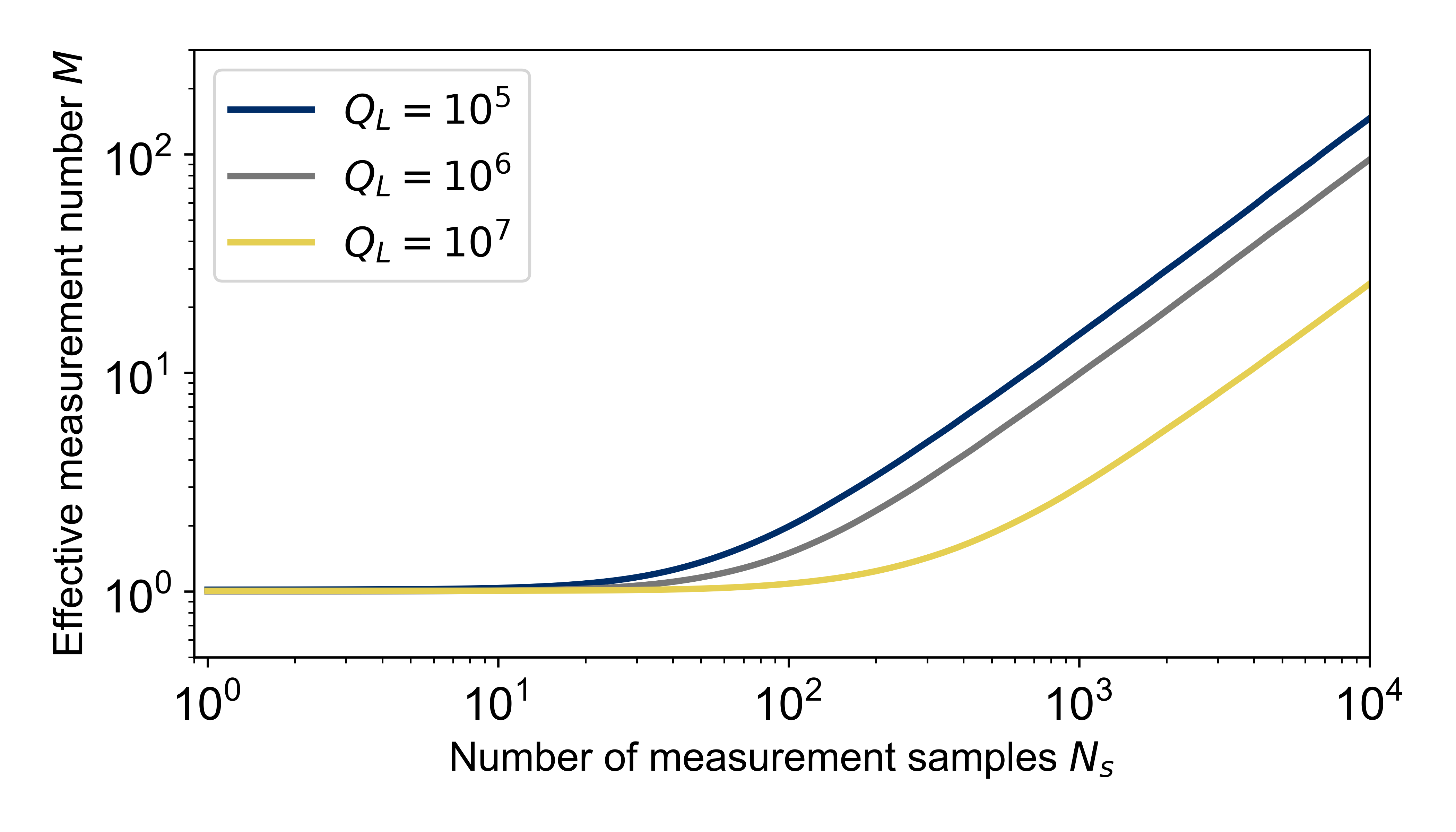}
    \caption{Effective measurement number $M$ of the integrated axion-induced intensity as a function of the number of measurement samples $N_s$. Dark blue, gray, and yellow curves show $Q_L=10^5,10^6,$ and $10^7$, respectively. The curves are obtained from the axion-only field simulation, without thermal noise or photon-counting shot noise.}
    \label{fig:Gamma shape parameter}
\end{figure}

As for integrated chaotic light\,\cite{Mandel1959,Goodman2015}, we obtain $M(N_s,Q_L)=\langle\Lambda_a\rangle^2/\mathrm{Var}(\Lambda_a)$ from the mean and variance of the simulated axion-only integrated intensity for each $N_s$ and $Q_L$. In general, $M$ need not be an integer. The simulation uses a cavity-filtered field at $1\,$GHz, sampled at intervals of $1/\Delta\nu_D$, for $10^4\leq Q_L\leq10^9$. Because the fluctuations arise from the random phases alone, $M$ is the same, within the numerical precision considered here, whether the component amplitudes are fixed, as in Cases 1 and 2, or fluctuating, as in Case 3. Cases 2 and 3 therefore give nearly the same photon-count statistics, and Fig.\,\ref{fig:Gamma shape parameter} shows only the Case 3 result for three representative quality factors.
In a simple approximation, $\Lambda_a$ is treated like $\Lambda_{\mathrm{th}}$, as a Gamma distribution with mean $N_a$ and shape parameter $M$,
\begin{equation}
\Lambda_a\approx{\rm Gamma}\!\left(M,\frac{N_a}{M}\right).
\end{equation}
This form depends only on $N_a$ and $M$. The RSNR results below are computed from the exact count distribution including thermal photons (Appendix\,C), and the Gamma approximation is shown only for comparison.

The same behavior is found in a recent quantum treatment of the axion-induced photon count without thermal noise: the count distribution interpolates from a geometric distribution for integration times shorter than the coherence time to a negative binomial distribution for longer ones\,\cite{Bao2026}. Both correspond to Poisson counting of a Gamma-distributed intensity, with $M=1$ and $M\gg1$, respectively. Between these limits, Ref.\,\cite{Bao2026} gives the exact distribution as an integral over the axion-field distribution. As shown in Appendix\,C, the Gamma form closely follows the simulated $\Lambda_a$ in these two limits and deviates mainly in the low-intensity tail at intermediate $M$.

\textit{Combined counts.} The axion-induced and thermal fields superpose in the same detected modes, so the detector counts photons from their combined intensity. Let $a_\ell(t)$ and $b_\ell(t)$ denote the axion-induced and thermal field amplitudes in the $\ell$-th measurement interval of duration $\tau_{\mathrm{int}}$, normalized so that their squared magnitudes are detected photon fluxes. The integrated intensity in this interval is $I_\ell=\int_0^{\tau_{\mathrm{int}}}|a_\ell(t)+b_\ell(t)|^2\,dt$, and for each realization of $I_\ell$ the count $n_\ell$ is Poisson distributed with mean $N_{\mathrm{dark}}+I_\ell$.
Besides the separate axion and thermal intensities, $I_\ell$ contains the interference term $2\mathrm{Re}\int a_\ell(t)b_\ell^*(t)\,dt$. Because the two fields are independent, this term has zero mean, but it adds $2n_{\mathrm{th}}N_a$ to the variance. Averaging over independently generated axion and thermal fields therefore gives

\begin{align}
    \langle n_\ell\rangle &= N_b+N_a\,, \\
    {\rm Var}(n_\ell)     &= \sigma_b^{2}+N_a+\frac{N_a^2}{M}+2n_{\mathrm{th}}N_a\,.
\end{align}

The interference term $2n_{\mathrm{th}}N_a$ in the axion-present variance is controlled by the thermal occupation. It is therefore suppressed at high frequency or low temperature, where $h\nu_c\gg k_BT_{\mathrm{phys}}$, as the values below Eq.\,\eqref{eq:nth} show.

In summary, the axion-present variance exceeds the background variance $\sigma_b^2$ by three terms. The term $N_a$ is the Poisson shot noise of the axion photons, $N_a^2/M$ comes from the intensity fluctuations of the axion field, and $2n_{\mathrm{th}}N_a$ comes from its interference with the thermal field. The second term is largest at $M\approx1$ and is the source of the finite-sample effects discussed below.

\subsection{Required SNR}
With the count distributions above, the RSNR for the SPD is determined in the same way as for the linear amplifier (Sec.\,\ref{subsec:linamp_RSNR}), with count probabilities in place of continuous densities. The background-limited photon-counting SNR is defined as ${\rm SNR}\equiv N_a/\sigma_b$, the mean axion-induced count in units of the background standard deviation, and the RSNR is the value of this SNR at which the error-probability criteria $(\alpha,\beta)$ are met. The coupling overestimation factor then follows from Eq.\,\eqref{eq:overestimation}.

\begin{table}[h!]
    \centering
    \begin{tabular}{c c}
        \hline
        Parameter & Value \\
        \hline
        $\Delta\nu_D$ & $0.1\,\mathrm{MHz}$ \\
        $\Gamma_{\rm{dark}}$ & $100\,\mathrm{Hz}$ \\
        $T_{\rm{phys}}$ & $40\,\mathrm{mK}$ \\
        $\nu_{c}$ & $1\,\mathrm{GHz}$ \\
        $Q_{L}$ & $10^{5}$, $10^{7}$ \\
        \hline
    \end{tabular}
    \caption{Parameters used to calculate the RSNR for the SPD in Fig.\,\ref{fig:coupling_overestimate_1GHz}. The total detection efficiency is set to unity.}
    \label{tab:photon_counting_parameters}
\end{table}

The numerical parameters used in the RSNR calculation are summarized in Table\,\ref{tab:photon_counting_parameters}. The reference dark-count rate is motivated by Ref.\,\cite{PhysRevX.15.021031}.
With the detector bandwidth $\Delta\nu_D=0.1\,\mathrm{MHz}$, the thermal rate $\Gamma_{\mathrm{th}}=n_{\mathrm{th}}\Delta\nu_D$ at $\nu_{c}=1\,\mathrm{GHz}$ is approximately $43\,\mathrm{kHz}$, well above the reference dark-count rate. At higher frequencies, the thermal occupation decreases and dark counts can dominate the background distribution. The same photon-count model and RSNR calculation apply with the corresponding background rates.

\begin{figure}[htbp] 
\includegraphics[width=\linewidth]{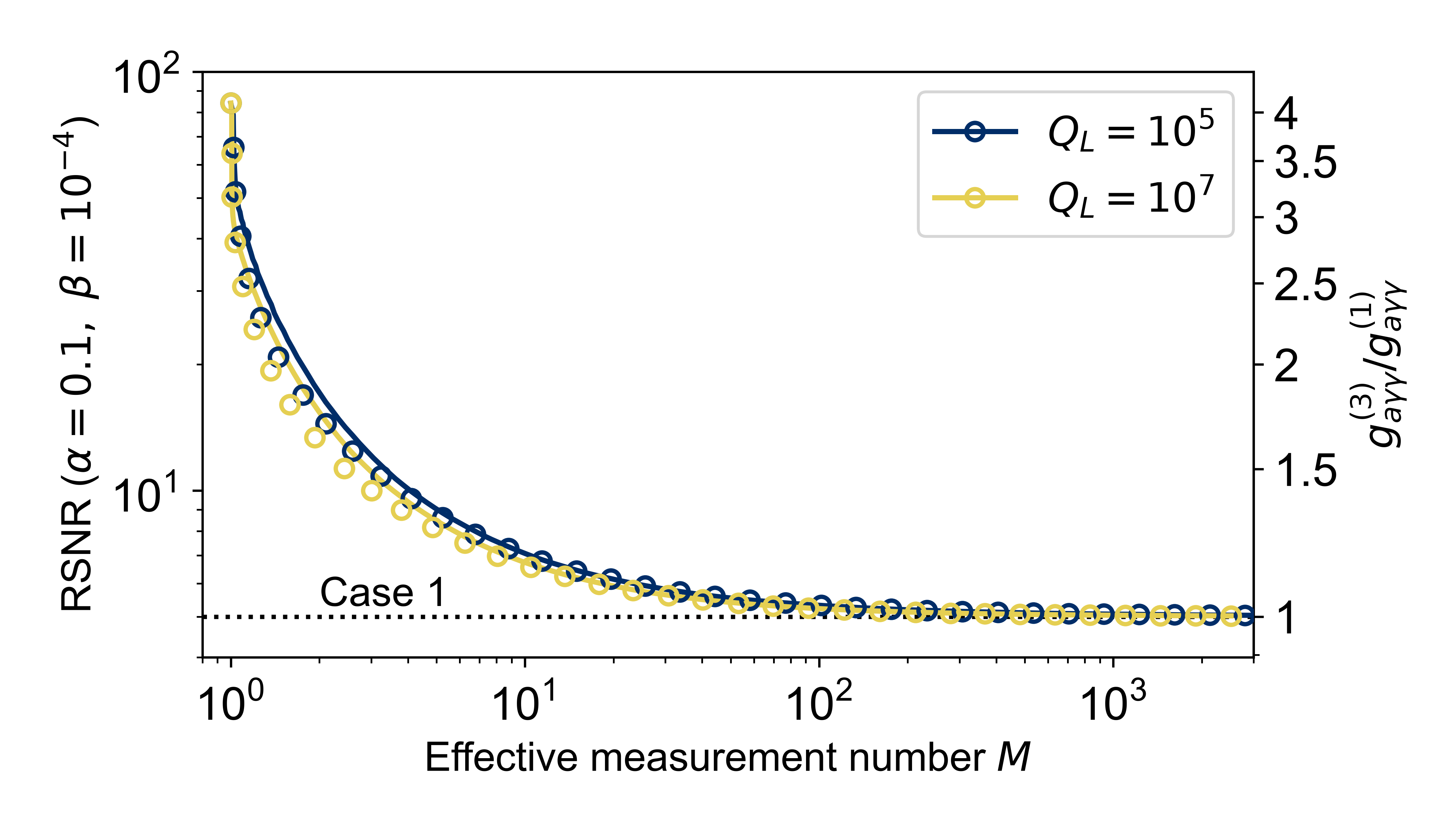}
    \caption{RSNR required for $(\alpha,\beta)=(0.1,10^{-4})$ as a function of the effective measurement number $M$. The black dotted line marks Case 1, the fixed $\mathrm{RSNR}=5.0$, while the dark blue and yellow open circles show the Case 3 result for $Q_L=10^{5}$ and $10^{7}$, respectively, computed from the exact count distribution (Appendix\,C). The solid curves of the same colors show the corresponding Gamma approximation at the same $M$. At intermediate $M$, the RSNR for $Q_L=10^7$ lies slightly below that for $Q_L=10^5$, because the same $M$ requires more samples $N_s$ at higher $Q_L$ (Fig.\,\ref{fig:Gamma shape parameter}), so the background count is larger and closer to Gaussian. The two results merge at larger $M$. The right axis shows the coupling overestimation factor of Eq.\,\eqref{eq:overestimation}.}
    \label{fig:coupling_overestimate_1GHz}
\end{figure}

We present the SPD results in terms of the effective measurement number $M$, which is related to the number of measurement samples $N_s$ by the map in Fig.\,\ref{fig:Gamma shape parameter}. For the SPD, $M$ plays the role that $N_{\mathrm{eff}}$ plays for the linear amplifier. Figure\,\ref{fig:coupling_overestimate_1GHz} shows the RSNR for $(\alpha,\beta)=(0.1,10^{-4})$ as a function of $M$ for two representative $Q_{L}$.

The RSNR reaches about 90 at $M\approx1$, where the integration contains only about one effectively independent measurement. This corresponds to a coupling overestimation factor of about 4. The RSNR exceeds 5.0 because the fluctuations of the axion-induced intensity, like those of the thermal intensity, add a broadening $N_a^2/M$ to the count variance. As $M$ increases, this broadening becomes less important, and the RSNR approaches 5.0 in the large-$M$ Gaussian limit.

\subsection{Scan rate and optimization}
Since the RSNR depends on $M$ and $Q_L$, the antenna coupling and the effective measurement number at which the scan rate is maximal differ from those for a fixed RSNR. The scan rate is written first, and the optimum is then obtained numerically. In short, the optimized scan rate follows the fixed-RSNR scan rate at low $Q_c$, whereas at high $Q_c$ the optimized scan rate saturates below the fixed-RSNR scan rate [Fig.\,\ref{fig:spd_joint}~(c)].

\textit{Scan rate.} When the dwell time is chosen such that the target coupling is reached with $\mathrm{SNR}=\mathrm{RSNR}$, the scan rate can be written as
\begin{equation}
    \frac{d\nu}{dt} =\frac{\Delta\nu_{\mathrm{tune}}}{\Delta t}\propto \frac{\kappa}{1+\kappa}\frac{1}{\mathrm{RSNR}(M;Q_{L})\sqrt{M}}\,.
\label{eq:SPD_scanrate_opt}
\end{equation}
Equation\,\eqref{eq:SPD_scanrate_opt} is derived in Appendix\,B, including a $Q_L$-dependent prefactor omitted here. At fixed detector bandwidth and background rates, the SPD SNR in Eq.\,\eqref{eq:appB_snr1} gives the explicit coupling dependence,
\begin{equation}
\frac{\Delta\nu_{\mathrm{tune}}}{\Delta t}
\propto
\frac{g_{a\gamma\gamma}^{4}}{\mathrm{RSNR}^{2}}
\left(\frac{\kappa}{1+\kappa}\right)^{2}
Q_{\mathrm{eff}}\,.
\label{eq:SPD_SR}
\end{equation}
At fixed RSNR and $Q_L\ll Q_a$, the coupling dependence reduces to the result already discussed in Sec.\,\ref{subsec:linamp_scanrate}, with optimum $\kappa=2$. Increasing $Q_c$ brings $Q_{\mathrm{eff}}$ toward $Q_a$, while stronger coupling ($\kappa\rightarrow \infty$) increases the extraction factor $(\kappa/(1+\kappa))^2$.

\begin{figure}[h!]
\includegraphics[width=\linewidth]{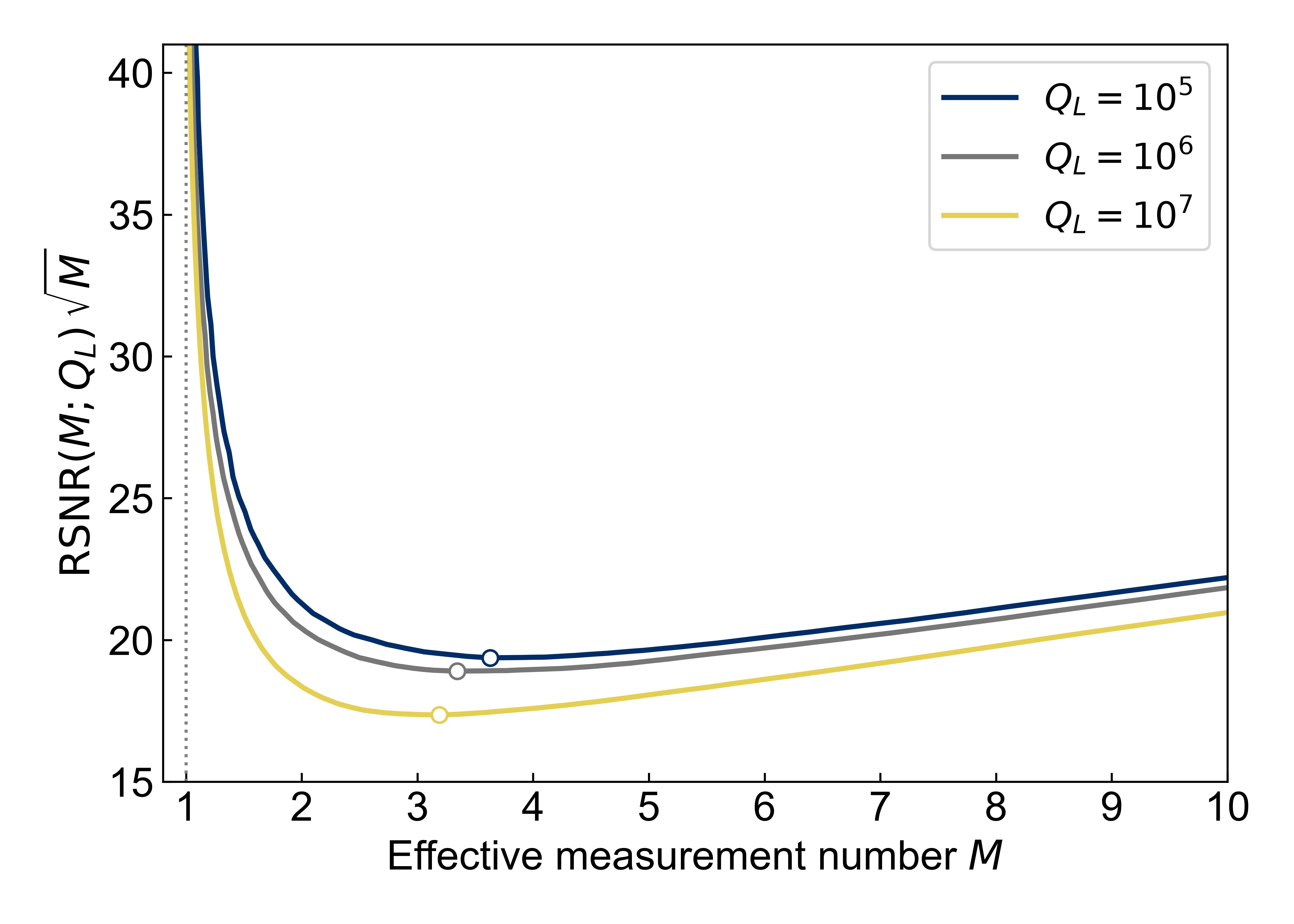}
    \caption{Statistical cost factor $\mathrm{RSNR}(M;Q_L)\sqrt{M}$ as a function of the effective measurement number $M$. Dark blue, gray, and yellow curves show $Q_L=10^5,10^6,$ and $10^7$, respectively. The dotted line marks $M=1$. The white circles mark the minima for each $Q_L$, which lie at $M\approx3$--4. The optimization is restricted to $M\geq1$.}
    \label{fig:spd_N_opt}
\end{figure}

\begin{figure}[h!]
  \includegraphics[width=\linewidth]{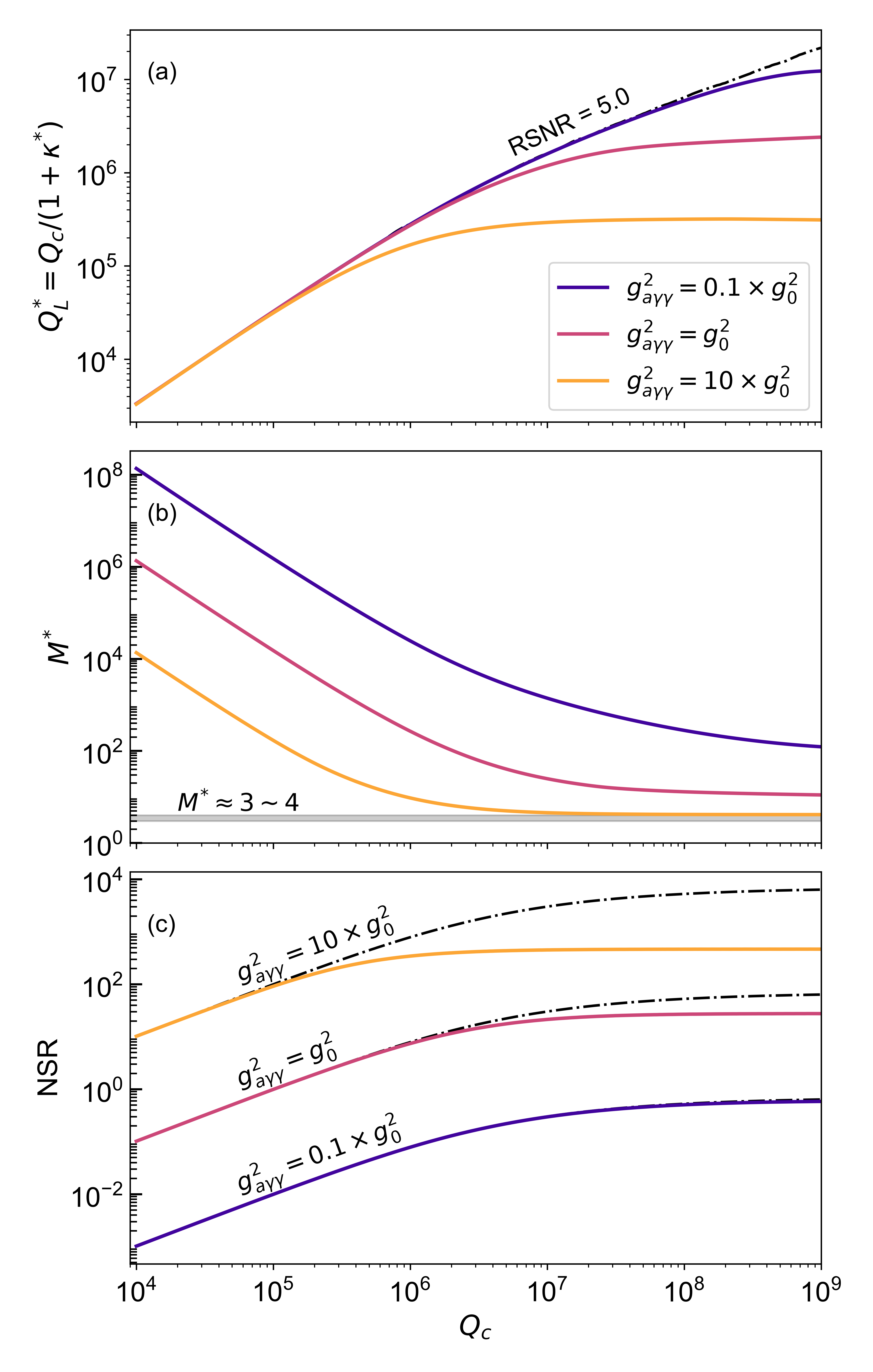}
    \caption{(a) Optimized loaded quality factor $Q_L^{*}=Q_c/(1+\kappa^{*})$, (b) effective measurement number $M^*$, and (c) normalized SPD scan rate as functions of the unloaded cavity quality factor $Q_c$. The black dash-dotted curves in (a) and (c) show Case 1, the fixed-$\mathrm{RSNR}=5.0$ results, whereas the colored curves show the optimized Case 3 results. Purple, magenta, and orange curves correspond to $g_{a\gamma\gamma}^2/g_0^2=0.1,1,$ and $10$, respectively. The gray region in (b) marks $M^*\approx3$--4, the range of the minima in Fig.\,\ref{fig:spd_N_opt}. The optimized $M^*$ for the largest target coupling lies slightly above this range because $\mathrm{RSNR}\sqrt{M}$ is nearly flat around its minimum, so the $Q_L$-dependent prefactor of Eq.\,\eqref{eq:appB_SPD_M} shifts $M^*$ with a negligible change in the scan rate.}
    \label{fig:spd_joint}
\end{figure}

As for the linear amplifier, the role of averaging is clearest in the large-$\kappa$ limit, where the explicit factor $\kappa/(1+\kappa)$ in Eq.\,\eqref{eq:SPD_scanrate_opt} approaches unity. At a given $Q_L$, a smaller statistical cost factor $\mathrm{RSNR}(M;Q_L)\sqrt{M}$ then corresponds to a higher scan rate. Figure\,\ref{fig:spd_N_opt} shows this factor for $Q_L=10^5$, $10^6$, and $10^7$. It has a minimum at $M\approx3$--4 for all three values, because at small $M$ the RSNR grows faster than $1/\sqrt{M}$. Away from the large-$\kappa$ limit, $Q_L=Q_c/(1+\kappa)$ also enters the RSNR, so $M$ and $\kappa$ must be optimized together. The minimum in Fig.\,\ref{fig:spd_N_opt} therefore gives the optimal $M$ only in the large-$\kappa$ limit, where the optimizations over $M$ and $\kappa$ decouple.

\textit{Optimization.} For each $Q_c$ and target coupling $g_{a\gamma\gamma}$, we scan candidate pairs $(M,\kappa)$. These values determine the photon-count distributions and RSNR. We retain pairs whose SNR reaches the RSNR and maximize the scan rate over this feasible set. The optimum is $(M^*,\kappa^*)$, with $Q_L^*=Q_c/(1+\kappa^*)$.

As in Sec.\,\ref{subsec:linamp_scanrate}, the reference configuration $(Q_{c,0},\kappa_0)=(10^5,2)$ is used for the baseline target $g_{a\gamma\gamma}=g_0$. With $Q_{L,0}=Q_{c,0}/(1+\kappa_0)$, the reference number of measurement samples is $N_{s,0}=3\times10^5$, corresponding to $M(N_{s,0},Q_{L,0})=1.5\times10^4$. This reference lies in the many-sample regime, where $M\propto N_s$. The scaling $N_s\propto g_{a\gamma\gamma}^{-4}$ gives $N_s=100\times N_{s,0}$ and $0.01 \times N_{s,0}$ for $g_{a\gamma\gamma}^2/g_0^2=0.1$ and $10$, respectively. The corresponding values are $M=1.5\times10^6$ and $1.5\times10^2$, compared with $1.5\times10^4$ at the baseline. The resulting optimized parameters are shown in Fig.\,\ref{fig:spd_joint}.

Figures\,\ref{fig:spd_joint}~(a) and \ref{fig:spd_joint}~(b) show how the target coupling changes the optimized operating point. For the smallest target coupling (purple curve), a larger $M^*$ is required, and the result remains closer to the fixed-$\mathrm{RSNR}=5.0$ result over a wider range of $Q_c$. For the largest target coupling (orange curve), this coupling is instead reached with a smaller $M^*$ and stronger antenna overcoupling ($\kappa\gg 1$), which lowers $Q_L^*$. The effective measurement number then approaches $M^*\approx4$, close to the minimum of Fig.\,\ref{fig:spd_N_opt}, whereas $M^*$ for the two smaller target couplings remains above $M\approx3$--4 throughout the plotted interval.

Figure\,\ref{fig:spd_joint}~(c) shows the corresponding normalized scan rate (NSR), defined in Eq.\,\eqref{eq:norm_scan_rate} and evaluated at $(M^*,Q_L^*)$, together with the Case-1 reference obtained by setting $\mathrm{RSNR}=5.0$ in Eq.\,\eqref{eq:SPD_SR}.
At low $Q_c$, $M$ is large, so $\mathrm{RSNR}=5.0$ and the corresponding scan rate are recovered. At higher $Q_c$, the RSNR exceeds 5.0, reducing the rate below the fixed-RSNR estimate.

The scan rate eventually saturates as a function of $Q_{c}$, as for the linear amplifier. Unlike the linear amplifier, however, the SPD noise bandwidth is set by the detector bandwidth, so the background does not depend on the cavity parameters. In the high-$Q_c$ regime, $Q_{\mathrm{eff}}\approx Q_a$, and $Q_L^*$ and $M^*$ approach constants, so the RSNR also becomes constant. Equation\,\eqref{eq:SPD_SR} then gives a saturated scan rate. Because $M^*$ differs for each target coupling and the corresponding RSNR exceeds 5.0, the saturation level lies below the fixed-RSNR curve by an amount that depends on the target coupling. For the largest target coupling, saturation is reached within the plotted range, whereas for the smaller target couplings it is reached only at higher $Q_c$. Overall, the Case 3 results depart from Case 1 at high $Q_c$ because $M$ is reduced and the RSNR is then set by the full count distribution rather than by its Gaussian limit.

\section{Benchmark scan rates}
\label{sec:benchmark}
In Secs.\,\ref{sec:amplifier} and \ref{sec:photon_counting}, the RSNR and the scan rate were obtained for various types of readout as functions of the number of averages, with the stochastic nature of the axion included. Here, we evaluate how strongly these results affect current and future haloscope searches. The finite-sample correction cannot be summarized by a single number of measurements below which it becomes important. In an actual search, the number of measurements needed to reach a given target coupling is set jointly by the scan strategy and by experimental parameters, including the cavity quality factor, magnetic field, cavity volume, system noise, detector bandwidth, and dark-count rate. We therefore express the correction as a change in scan rate, which can be compared directly across readouts and experimental configurations. Case 1 is used as the reference and is compared with Case 3. Case 2 is an intermediate approximation and is therefore not reported separately in the final benchmark.

At the reference operating points of large-volume, near-quantum-limited searches such as CAPP-12TB\,\cite{PhysRevX.14.031023} and ADMX\,\cite{PhysRevLett.134.111002}, enough measurements are typically accumulated for the large-sample approximation to remain valid. Finite-sample corrections can become more important, however, for superconducting high-$Q_c$ cavities, lower-noise readout, single-photon detectors, or the larger KSVZ target coupling. All these techniques reduce the number of measurements required per tuning step but the finite-sample correction takes some of these advantages back. The comparison of Cases 1 and 3 for CAPP-12TB-like configurations is given in Table\,\ref{tab:benchmark}.

For each configuration, $d\nu^0/dt$ denotes the fixed-RSNR scan rate and $d\nu^*/dt$ the corrected rate. Linear-amplifier rates are scaled from the $0.4\,{\rm MHz/hr}$ reference [Eq.~(4) of Ref.\,\cite{PhysRevX.14.031023}], and the fixed-RSNR rate is evaluated at the reference coupling $\kappa=2$. SPD rates are calculated from the corresponding conversion power [Eq.~(1) of Ref.\,\cite{PhysRevX.14.031023}], and the fixed-RSNR rate is optimized over $\kappa$ and $M$. At fixed RSNR, Eq.\,\eqref{eq:SPD_SR} is maximized at $\kappa=2$ only for $Q_L\ll Q_a$. At $Q_c=10^7$, $Q_{\mathrm{eff}}$ approaches $Q_a$ and the optimum moves to $\kappa^0\approx5$, so the SPD reference is not fixed at $\kappa=2$. All corrected rates are optimized over $\kappa$ and the number of averages ($N_{\mathrm{eff}}$ or $M$), so the scan-rate reductions found in Secs.\,\ref{sec:amplifier} and \ref{sec:photon_counting} persist after optimization.

The numbers $N^0$ and $M^0$ are evaluated at the fixed-RSNR operating point, before the finite-sample correction is applied. For the linear-amplifier rows of Table\,\ref{tab:benchmark}, $N^0\approx\Delta t\,\Delta\nu_{\mathrm{sig}}$, which is distinct from the horizontal-combination quantity $N_{\mathrm{eff}}$ of Sec.\,\ref{subsec:horizontal}. For the SPD rows of Table\,\ref{tab:benchmark}, $M^0$ is obtained from $N_s=\Delta t\,\Delta\nu_D$ through the map $M(N_s,Q_L)$ evaluated at $Q_L=Q_c/(1+\kappa^0)$. Both readouts are evaluated at $T_{\mathrm{phys}}=40\,{\rm mK}$. At $1.1\,$GHz, thermal photons dominate the SPD background for the dark-count rates considered. The additional $3\,$GHz row represents an optimistic high-$Q_c$, low-dark-count regime with reduced thermal occupation. The high-$Q_c$, low-system-noise, and low-dark-count configurations should be interpreted as illustrative future benchmarks rather than projections for a specific experiment.

\begin{table*}[t!]
    \centering
    \begin{tabular*}{\textwidth}{@{\extracolsep{\fill}} l c c c c c c c c c}
        \hline\hline
        \multicolumn{4}{c}{} 
        & \multicolumn{3}{c}{DFSZ}
        & \multicolumn{3}{c}{KSVZ} \\
        \cline{5-7}\cline{8-10}
        Readout
        & $\nu_c$
        & $Q_c$
        & $T_{\mathrm{sys}}/\Gamma_{\mathrm{dark}}$
        & $N^0/M^{0}$
        & $d\nu^0/dt$
        & $d\nu^*/dt$
        & $N^0/M^{0}$
        & $d\nu^0/dt$
        & $d\nu^*/dt$ \\
        \hline
        Linear amplifier & 1.1\,GHz & $10^5$ & 0.2\,K
        & $\sim 3\times10^{5}$ & 0.14\,MHz/hr & 0.14\,MHz/hr
        & $\sim 6\times10^{3}$ & 7.27\,MHz/hr & 6.97\,MHz/hr \\

        Linear amplifier & 1.1\,GHz & $10^7$ & 0.2\,K
        & $\sim 50$ & 10.8\,MHz/hr & $\mathbf{7.04\,MHz/hr}$
        & $\sim 1$ & 0.57\,GHz/hr & $\mathbf{0.11\,GHz/hr}$ \\

        Linear amplifier & 1.1\,GHz & $10^7$ & 0.1\,K
        & $\sim 12$ & 43.4\,MHz/hr & $\mathbf{20.6\,MHz/hr}$
        & $\sim 1$ & 2.29\,GHz/hr & $\mathbf{0.25\,GHz/hr}$ \\

        SPD & 1.1\,GHz & $10^5$ & $1\,$kHz
        & $\sim 3\times10^{6}$ & 25.7\,kHz/hr & 25.6\,kHz/hr
        & $\sim 5\times10^{4}$ & 1.36\,MHz/hr  & 1.35\,MHz/hr \\

        SPD & 1.1\,GHz & $10^7$ & $1\,$kHz
        & $\sim 2\times10^{3}$ & 0.78\,MHz/hr & 0.77\,MHz/hr
        & $\sim 4\times10^{1}$ & 41.1\,MHz/hr & $\mathbf{34.6\,MHz/hr}$ \\
        
        SPD & 1.1\,GHz & $10^7$ & $100\,$Hz
        & $\sim 2\times10^{3}$ & 0.79\,MHz/hr & 0.78\,MHz/hr
        & $\sim 4\times10^{1}$ & 41.8\,MHz/hr & $\mathbf{35.2\,MHz/hr}$ \\

        SPD & 3.0\,GHz & $10^7$ & $100\,$Hz
        & $\sim 4\times10^{2}$ & 36.0\,MHz/hr & $\mathbf{32.2\,MHz/hr}$
        & $\sim 8$ & 1.90\,GHz/hr & $\mathbf{0.92\,GHz/hr}$ \\
        \hline\hline
    \end{tabular*}
    \caption{Scan rates of Cases 1 and 3 for CAPP-12TB-like benchmark configurations. The pairs $(N^0,T_{\mathrm{sys}})$ and $(M^0,\Gamma_{\mathrm{dark}})$ apply to linear-amplifier and SPD readouts, respectively, and $N^0$ and $M^0$ are evaluated at the fixed-RSNR operating point. The rates $d\nu^0/dt$ are calculated with the fixed $\mathrm{RSNR}=5.0$ of Case 1, whereas the corrected rates $d\nu^*/dt$ are calculated with the RSNR of Case 3, obtained from the full distributions. Boldface indicates $d\nu^*/dt<0.9\,d\nu^0/dt$.}
    \label{tab:benchmark}
\end{table*}

Two regimes are seen in Table\,\ref{tab:benchmark}. At the reference low-$Q_c$ operating point, the results for both the DFSZ and KSVZ targets remain close to the large-sample limit. At higher $Q_c$ or lower system noise, the required $N^{0}$ or $M^{0}$ is smaller, so departures from the large-sample approximation and the effects of axion-field stochasticity become more important. In the high-$Q_c$ linear-amplifier benchmarks, the corrected rate is lower than the fixed-RSNR rate by a factor of about 1.5--2 for the DFSZ target and 5--10 for the KSVZ target.

In the SPD benchmarks at $1.1\,$GHz, the thermal background keeps $M$ large, so the scan rate for the DFSZ target remains close to the fixed-RSNR rate. For the high-$Q_c$ configurations, the scan rate for the KSVZ target is nevertheless reduced by about $16\%$. At $3\,$GHz, the lower thermal occupation makes the departure from the large-sample approximation more visible, and the scan rates for the DFSZ and KSVZ targets are reduced by about $11\%$ and $52\%$, respectively.

Overall, the large-sample approximation remains adequate at the low-$Q_c$ reference, whereas for configurations combining high $Q_c$, low background, and a larger target coupling, the required SNR should be calculated directly from the full test-statistic distributions.


\section{Conclusion}
\label{sec:discussion}
In this work, we analyzed how the intrinsic stochasticity of the axion field, described by the Standard Halo Model, affects the discovery reach of cavity haloscopes. For current large-volume searches with low-$Q_c$ cavities, the resulting corrections are small. For next-generation searches with high-$Q_c$ cavities or single-photon readout, however, the corrections become significant and can reduce the scan rate by up to an order of magnitude.

Because of the stochastic nature of the axion, the RSNR for both linear amplifiers and SPDs becomes several times larger than the conventional value of 5.0 when the number of measurements is small. Compared with the conventional fixed-RSNR of 5 result, this larger RSNR limits the gain in scan rate from a higher cavity quality factor. For a linear amplifier, the fixed-RSNR scan rate grows linearly with $Q_c$, whereas the optimized rate eventually saturates. For an SPD, both rates saturate at high $Q_c$, but the optimized rate saturates at a lower level. In the benchmarks of Sec.\,\ref{sec:benchmark}, the optimized rate is lower than the fixed-RSNR rate by up to a factor of about 10 for a linear amplifier with high $Q_c$ and low system noise, and by about 2 for an SPD with high $Q_c$ and a low dark-count rate, with the largest reductions for the KSVZ target.

Although the numerical results presented here are obtained for the Standard Halo Model, the statistical framework is not restricted to its lineshape. For another halo model that remains a random superposition of many modes, $\mathcal{D}_a(\nu)$ can be replaced with the model-specific spectral distribution, and $N_{\mathrm{eff}}$ or $M$ can be recomputed. For a sufficiently cold stream or caustic-flow component\,\cite{Sikivie1998Caustic}, however, the effective number of contributing modes may be small, in which case the field-amplitude distribution itself must also be reconsidered. The resulting RSNR and scan rate are therefore model dependent, but the same procedure can be applied beyond the Standard Halo Model.

Overall, the full test-statistic distributions appropriate to the readout, halo model, and measurement duration should be used in sensitivity projections. The size of the correction varies between experiments, but the same procedure applies to all finite observations and reduces to the Gaussian approximation when its conditions are satisfied.

\section*{Acknowledgements}
This research is primarily supported by the
 Cluster of Excellence ``Precision Physics, Fundamental Interactions, and Structure of Matter'' (PRISMA++ EXC 2118/2) funded by the German Research Foundation (DFG) within the German Excellence Strategy (Project ID 390831469), and by the COST Action within the project COSMIC WISPers (Grant No. CA21106).
Y. K. was supported by the Alexander von Humboldt Foundation and by the Institute for Basic Science (No. IBS-R040-Y1-2026-a00).
J. J. was supported by the Knut and Alice Wallenberg Foundation.
LLM artificial intelligence agents were used to assist the editing of this manuscript, but all scientific results, concepts and claims represent original work by the human authors listed.

\bibliographystyle{apsrev4-1}
\bibliography{main}

@article{PecceiQuinn:PRL:1977,
  title = {$\mathrm{CP}$ Conservation in the Presence of Pseudoparticles},
  author = {Peccei, R. D. and Quinn, Helen R.},
  journal = {Phys. Rev. Lett.},
  volume = {38},
  issue = {25},
  pages = {1440--1443},
  numpages = {0},
  year = {1977},
  month = {Jun},
  publisher = {American Physical Society},
  doi = {10.1103/PhysRevLett.38.1440},
  url = {https://link.aps.org/doi/10.1103/PhysRevLett.38.1440}
}

@article{PecceiQuinn:1977prd,
	author = {{Peccei}, R.~D. and {Quinn}, H.~R.},
	journal = {Phys. Rev. D},
	month = sep,
	pages = {1791-1797},
	title = {{Constraints imposed by CP conservation in the presence of pseudoparticles}},
	volume = 16,
	year = 1977}

@article{Preskill:PLB:1983,
title = {Cosmology of the invisible axion},
journal = {Phys. Lett. B},
volume = {120},
number = {1},
pages = {127-132},
year = {1983},
issn = {0370-2693},
doi = {https://doi.org/10.1016/0370-2693(83)90637-8},
url = {https://www.sciencedirect.com/science/article/pii/0370269383906378},
author = {John Preskill and Mark B. Wise and Frank Wilczek}
}

@article{Abbott:PLB:1983,
title = {A cosmological bound on the invisible axion},
journal = {Phys. Lett. B},
volume = {120},
number = {1},
pages = {133-136},
year = {1983},
issn = {0370-2693},
doi = {https://doi.org/10.1016/0370-2693(83)90638-X},
url = {https://www.sciencedirect.com/science/article/pii/037026938390638X},
author = {L.F. Abbott and P. Sikivie}
}

@article{Dine:PLB:1983,
title = {The not-so-harmless axion},
journal = {Phys. Lett. B},
volume = {120},
number = {1},
pages = {137-141},
year = {1983},
issn = {0370-2693},
doi = {https://doi.org/10.1016/0370-2693(83)90639-1},
url = {https://www.sciencedirect.com/science/article/pii/0370269383906391},
author = {Michael Dine and Willy Fischler}
}

@article{Sikivie1983PRL,
	author = {Sikivie, P.},
	journal = {Phys. Rev. Lett.},
	month = {Oct},
	pages = {1415--1417},
	title = {Experimental Tests of the "Invisible" Axion},
	volume = {51},
	year = {1983}}

@article{Sikivie1985PRD,
  title = {Detection rates for ``invisible''-axion searches},
  author = {Sikivie, P.},
  journal = {Phys. Rev. D},
  volume = {32},
  issue = {11},
  pages = {2988--2991},
  numpages = {0},
  year = {1985},
  month = {Dec},
  publisher = {American Physical Society},
  doi = {10.1103/PhysRevD.32.2988},
  url = {https://link.aps.org/doi/10.1103/PhysRevD.32.2988}
}

@article{Sikivie_RevModPhys.93.015004,
	author = {Sikivie, Pierre},
	journal = {Rev. Mod. Phys.},
	month = {Feb},
	pages = {015004},
	title = {Invisible axion search methods},
	volume = {93},
	year = {2021}}

@article{kim1979weak,
  title={Weak-interaction singlet and strong CP invariance},
  author={Kim, Jihn E},
  journal={Physical Review Letters},
  volume={43},
  number={2},
  pages={103},
  year={1979},
  publisher={APS}
}

@article{shifman1980can,
  title={Can confinement ensure natural CP invariance of strong interactions?},
  author={Shifman, Mikhail A and Vainshtein, AI and Zakharov, Valentin I},
  journal={Nuclear Physics B},
  volume={166},
  number={3},
  pages={493--506},
  year={1980},
  publisher={Elsevier}
}

@article{dine1981simple,
  title={A simple solution to the strong CP problem with a harmless axion},
  author={Dine, Michael and Fischler, Willy and Srednicki, Mark},
  journal={Physics letters B},
  volume={104},
  number={3},
  pages={199--202},
  year={1981},
  publisher={Elsevier}
}

@article{zhitnitskii1980possible,
  title={Possible suppression of axion-hadron interactions},
  author={Zhitnitskii, AP},
  journal={Sov. J. Nucl. Phys.},
  volume={31},
  pages={260},
  number={2},
  year={1980},
  publisher={Institute of Nuclear Physics, Siberian Division, USSR Academy of Sciences}
}

@article{PhysRevD.99.023012,
  title = {Refinement of the standard halo model for dark matter searches in light of the Gaia Sausage},
  author = {Evans, N. Wyn and O'Hare, Ciaran A. J. and McCabe, Christopher},
  journal = {Phys. Rev. D},
  volume = {99},
  issue = {2},
  pages = {023012},
  numpages = {18},
  year = {2019},
  month = {Jan},
  publisher = {American Physical Society},
  doi = {10.1103/PhysRevD.99.023012},
  url = {https://link.aps.org/doi/10.1103/PhysRevD.99.023012}
}

@article{PhysRevD.97.123006,
  title = {Revealing the dark matter halo with axion direct detection},
  author = {Foster, Joshua W. and Rodd, Nicholas L. and Safdi, Benjamin R.},
  journal = {Phys. Rev. D},
  volume = {97},
  issue = {12},
  pages = {123006},
  numpages = {34},
  year = {2018},
  month = {Jun},
  publisher = {American Physical Society},
  doi = {10.1103/PhysRevD.97.123006},
  url = {https://link.aps.org/doi/10.1103/PhysRevD.97.123006}
}

@article{Centers:2021aa,
	author = {Centers, Gary P. and Blanchard, John W. and Conrad, Jan and Figueroa, Nataniel L. and Garcon, Antoine and Gramolin, Alexander V. and Kimball, Derek F. Jackson and Lawson, Matthew and Pelssers, Bart and Smiga, Joseph A. and Sushkov, Alexander O. and Wickenbrock, Arne and Budker, Dmitry and Derevianko, Andrei},
	journal = {Nature Communications},
	number = {1},
	pages = {7321},
	title = {Stochastic fluctuations of bosonic dark matter},
	volume = {12},
	year = {2021}}

@article{PhysRevD.105.035029,
	author = {Gramolin, Alexander V. and Wickenbrock, Arne and Aybas, Deniz and Bekker, Hendrik and Budker, Dmitry and Centers, Gary P. and Figueroa, Nataniel L. and Jackson Kimball, Derek F. and Sushkov, Alexander O.},
	journal = {Phys. Rev. D},
	month = {Feb},
	pages = {035029},
	title = {Spectral signatures of axionlike dark matter},
	volume = {105},
	year = {2022}}

@article{Deniz_prl_2021,
  title = {Search for Axionlike Dark Matter Using Solid-State Nuclear Magnetic Resonance},
  author = {Aybas, Deniz and Adam, Janos and Blumenthal, Emmy and Gramolin, Alexander V. and Johnson, Dorian and Kleyheeg, Annalies and Afach, Samer and Blanchard, John W. and Centers, Gary P. and Garcon, Antoine and Engler, Martin and Figueroa, Nataniel L. and Sendra, Marina Gil and Wickenbrock, Arne and Lawson, Matthew and Wang, Tao and Wu, Teng and Luo, Haosu and Mani, Hamdi and Mauskopf, Philip and Graham, Peter W. and Rajendran, Surjeet and Kimball, Derek F. Jackson and Budker, Dmitry and Sushkov, Alexander O.},
  journal = {Phys. Rev. Lett.},
  volume = {126},
  issue = {14},
  pages = {141802},
  numpages = {7},
  year = {2021},
  month = {Apr},
  publisher = {American Physical Society},
  doi = {10.1103/PhysRevLett.126.141802},
  url = {https://link.aps.org/doi/10.1103/PhysRevLett.126.141802}
}

@article{Lee:2022vvb,
    author = "Lee, Junyi and Lisanti, Mariangela and Terrano, William A. and Romalis, Michael",
    title = "{Laboratory Constraints on the Neutron-Spin Coupling of feV-Scale Axions}",
    eprint = "2209.03289",
    archivePrefix = "arXiv",
    primaryClass = "hep-ph",
    doi = "10.1103/PhysRevX.13.011050",
    journal = "Phys. Rev. X",
    volume = "13",
    number = "1",
    pages = "011050",
    year = "2023"
}

@article{Xu:2023vfn,
    author = "Xu, Zitong and others",
    title = "{Constraining ultralight dark matter through an accelerated resonant search}",
    eprint = "2309.16600",
    archivePrefix = "arXiv",
    primaryClass = "hep-ph",
    doi = "10.1038/s42005-024-01713-7",
    journal = "Commun. Phys.",
    volume = "7",
    number = "1",
    pages = "226",
    year = "2024"
}

@article{2020JCAP...03..066K,
	author = {{Kim}, Dongok and {Jeong}, Junu and {Youn}, SungWoo and {Kim}, Younggeun and {Semertzidis}, Yannis K.},
	journal = {Journal of Cosmology and Astroparticle Physics},
	month = mar,
	number = {3},
	pages = {066},
	title = {{Revisiting the detection rate for axion haloscopes}},
	volume = {2020},
	year = 2020}

@article{pgtg-3lhd,
	author = {Kuo, Chao-Lin and Bartram, Chelsea L. and Chou, Aaron S. and Dyson, Taj A. and Kurinsky, Noah A. and Rybka, Gray and Ruppert, Sephora and Wen, Osmond and Withers, Matthew O. and Yi, Andrew K. and Zhang, Cheng},
	journal = {Phys. Rev. D},
	month = {Jun},
	pages = {123018},
	title = {Maximizing quantum enhancement in axion dark matter experiments},
	volume = {111},
	year = {2025}}

@article{PhysRevD.96.123008,
	author = {Brubaker, B. M. and Zhong, L. and Lamoreaux, S. K. and Lehnert, K. W. and van Bibber, K. A.},
	journal = {Phys. Rev. D},
	month = {Dec},
	pages = {123008},
	title = {HAYSTAC axion search analysis procedure},
	volume = {96},
	year = {2017}}

@article{universe12040106,
	author = {Aybas, Deniz and Bekker, Hendrik and Budker, Dmitry and Ji, Wei and Kim, On and Kim, Younggeun and Jackson Kimball, Derek F. and Liu, Jia and Ma, Xiaolin and Salemi, Chiara P. and Semertzidis, Yannis K. and Sushkov, Alexander O. and Wei, Kai and Wickenbrock, Arne and Zhang, Yuzhe},
	journal = {Universe},
	number = {4},
	title = {Cavity, Lumped Circuit, and Spin-Based Detection of Axion Dark Matter: Differences and Similarities},
	volume = {12},
	pages = {106},
	year = {2026}}

@article{2010AA...523A..83S,
	author = {{Salucci, P.} and {Nesti, F.} and {Gentile, G.} and {Frigerio Martins, C.}},
	journal = {A\&A},
	pages = {A83},
	title = {The dark matter density at the Sun\'{}s location},
	volume = 523,
	year = 2010}

@article{localDM_Gaia,
	author = {{Wardana, M. Dafa} and {Wulandari, Hesti} and {Sulistiyowati} and {Khatami, Akbar H.}},
	journal = {EPJ Web Conf.},
	pages = {04002},
	title = {Determination of the local dark matter density using K-dwarfs from Gaia DR2},
	volume = 240,
	year = 2020}

@article{10.1093/mnras/stae034,
	author = {Ou, Xiaowei and Eilers, Anna-Christina and Necib, Lina and Frebel, Anna},
	journal = {Monthly Notices of the Royal Astronomical Society},
	month = {01},
	number = {1},
	pages = {693-710},
	title = {The dark matter profile of the Milky Way inferred from its circular velocity curve},
	volume = {528},
	year = {2024}}

@article{Lim_2025,
	author = {Lim, Sung Hak and Putney, Eric and Buckley, Matthew R. and Shih, David},
	journal = {Journal of Cosmology and Astroparticle Physics},
	month = {jan},
	number = {01},
	pages = {021},
	title = {Mapping dark matter in the Milky Way using normalizing flows and Gaia DR3},
	volume = {2025},
	year = {2025}}

@article{ALKENANY201711,
	author = {S. {Al Kenany} and M.A. Anil and K.M. Backes and B.M. Brubaker and S.B. Cahn and G. Carosi and Y.V. Gurevich and W.F. Kindel and S.K. Lamoreaux and K.W. Lehnert and S.M. Lewis and M. Malnou and D.A. Palken and N.M. Rapidis and J.R. Root and M. Simanovskaia and T.M. Shokair and I. Urdinaran and K.A. {van Bibber} and L. Zhong},
	journal = {Nuclear Instruments and Methods in Physics Research Section A: Accelerators, Spectrometers, Detectors and Associated Equipment},
	pages = {11-24},
	title = {Design and operational experience of a microwave cavity axion detector for the 20--100$\mu$eV range},
	volume = {854},
	year = {2017}
    }

@article{PhysRevApplied.21.014043,
  title = {Cyclically Operated Microwave Single-Photon Counter with Sensitivity of ${10}^{\ensuremath{-}22}\phantom{\rule{0.2em}{0ex}}\mathrm{W}/\sqrt{\mathrm{Hz}}$},
  author = {Balembois, L. and Travesedo, J. and Pallegoix, L. and May, A. and Billaud, E. and Villiers, M. and Est\`eve, D. and Vion, D. and Bertet, P. and Flurin, E.},
  journal = {Phys. Rev. Appl.},
  volume = {21},
  issue = {1},
  pages = {014043},
  numpages = {12},
  year = {2024},
  month = {Jan},
  publisher = {American Physical Society},
  doi = {10.1103/PhysRevApplied.21.014043},
  url = {https://link.aps.org/doi/10.1103/PhysRevApplied.21.014043}
}

@article{dbqj-qld5,
  title = {Enhancing the sensitivity of single-microwave-photon detection with bandwidth tunability},
  author = {Pallegoix, Louis and Travesedo, Jaime and May, Alexandre S. and Balembois, L\'eo and Vion, Denis and Bertet, Patrice and Flurin, Emmanuel},
  journal = {Phys. Rev. Appl.},
  volume = {25},
  issue = {4},
  pages = {044064},
  numpages = {13},
  year = {2026},
  month = {Apr},
  publisher = {American Physical Society},
  doi = {10.1103/dbqj-qld5},
  url = {https://link.aps.org/doi/10.1103/dbqj-qld5}
}

@article{PhysRevX.15.021031,
	author = {Braggio, C. and Balembois, L. and Di Vora, R. and Wang, Z. and Travesedo, J. and Pallegoix, L. and Carugno, G. and Ortolan, A. and Ruoso, G. and Gambardella, U. and D'Agostino, D. and Bertet, P. and Flurin, E.},
	journal = {Phys. Rev. X},
	month = {Apr},
	pages = {021031},
	title = {Quantum-Enhanced Sensing of Axion Dark Matter with a Transmon-Based Single Microwave Photon Counter},
	volume = {15},
	year = {2025}}

@article{PhysRevD.42.3572,
	author = {Turner, Michael S.},
	journal = {Phys. Rev. D},
	month = {Nov},
	pages = {3572--3575},
	title = {Periodic signatures for the detection of cosmic axions},
	volume = {42},
	year = {1990}}

@article{PhysRevLett.118.061302,
	author = {Brubaker, B. M. and Zhong, L. and Gurevich, Y. V. and Cahn, S. B. and Lamoreaux, S. K. and Simanovskaia, M. and Root, J. R. and Lewis, S. M. and Al Kenany, S. and Backes, K. M. and Urdinaran, I. and Rapidis, N. M. and Shokair, T. M. and van Bibber, K. A. and Palken, D. A. and Malnou, M. and Kindel, W. F. and Anil, M. A. and Lehnert, K. W. and Carosi, G.},
	journal = {Phys. Rev. Lett.},
	month = {Feb},
	pages = {061302},
	title = {First Results from a Microwave Cavity Axion Search at $24\text{ }\text{ }\ensuremath{\mu}\mathrm{eV}$},
	volume = {118},
	year = {2017}}

@article{PhysRevLett.133.051802,
	author = {Kim, Younggeun and Jeong, Junu and Youn, SungWoo and Bae, Sungjae and Lee, Kiwoong and van Loo, Arjan F. and Nakamura, Yasunobu and Oh, Seonjeong and Seong, Taehyeon and Uchaikin, Sergey and Kim, Jihn E. and Semertzidis, Yannis K.},
	journal = {Phys. Rev. Lett.},
	month = {Jul},
	pages = {051802},
	title = {Experimental Search for Invisible Dark Matter Axions around $22\text{ }\text{ }\mathrm{\ensuremath{\mu}}\mathrm{eV}$},
	volume = {133},
	year = {2024}}

@article{PhysRevX.14.031023,
	author = {Ahn, Saebyeok and Kim, JinMyeong and Ivanov, Boris I. and Kwon, Ohjoon and Byun, HeeSu and van Loo, Arjan F. and Park, SeongTae and Jeong, Junu and Lee, Soohyung and Kim, Jinsu and Kutlu, {\c{C}}a{\u{g}}lar and Yi, Andrew K. and Nakamura, Yasunobu and Oh, Seonjeong and Ahn, Danho and Bae, SungJae and Choi, Hyoungsoon and Choi, Jihoon and Chong, Yonuk and Chung, Woohyun and Gkika, Violeta and Kim, Jihn E. and Kim, Younggeun and Ko, Byeong Rok and Miceli, Lino and Lee, Doyu and Lee, Jiwon and Lee, Ki Woong and Lee, MyeongJae and Matlashov, Andrei and Parashar, Pallavi and Seong, Taehyeon and Shin, Yun Chang and Uchaikin, Sergey V. and Youn, SungWoo and Semertzidis, Yannis K.},
	journal = {Phys. Rev. X},
	month = {Aug},
	pages = {031023},
	title = {Extensive Search for Axion Dark Matter over 1 GHz with CAPP'S Main Axion Experiment},
	volume = {14},
	year = {2024}}

@article{PhysRevLett.134.111002,
  title = {ADMX Axion Dark Matter Bounds around $3.3\text{ }\text{ }\mathrm{\ensuremath{\mu}}\mathrm{eV}$ with Dine-Fischler-Srednicki-Zhitnitsky Discovery Ability},
  author = {Goodman, C. and Guzzetti, M. and Hanretty, C. and Rosenberg, L. J. and Rybka, G. and Sinnis, J. and Zhang, D. and Clarke, John and Siddiqi, I. and Chou, A. S. and Hollister, M. and Knirck, S. and Sonnenschein, A. and Caligiure, T. J. and Gleason, J. R. and Hipp, A. T. and Sikivie, P. and Solano, M. E. and Sullivan, N. S. and Tanner, D. B. and Khatiwada, R. and Carosi, G. and Cisneros, C. and Du, N. and Robertson, N. and Woollett, N. and Duffy, L. D. and Boutan, C. and Braine, T. and Lentz, E. and Oblath, N. S. and Taubman, M. S. and Daw, E. J. and Mostyn, C. and Perry, M. G. and Bartram, C. and Dyson, T. A. and Ruppert, S. and Withers, M. O. and Kuo, C. L. and McAllister, B. T. and Buckley, J. H. and Gaikwad, C. and Hoffman, J. and Murch, K. and Goryachev, M. and Hartman, E. and Quiskamp, A. and Tobar, M. E.},
  collaboration = {ADMX Collaboration},
  journal = {Phys. Rev. Lett.},
  volume = {134},
  issue = {11},
  pages = {111002},
  numpages = {7},
  year = {2025},
  month = {Mar},
  publisher = {American Physical Society},
  doi = {10.1103/PhysRevLett.134.111002},
  url = {https://link.aps.org/doi/10.1103/PhysRevLett.134.111002}
}

@article{PhysRevApplied.17.L061005,
  title = {Biaxially Textured ${\mathrm{YBa}}_{2}{\mathrm{Cu}}_{3}{\mathrm{O}}_{7\ensuremath{-}x}$ Microwave Cavity in a High Magnetic Field for a Dark-Matter Axion Search},
  author = {Ahn, Danho and Kwon, Ohjoon and Chung, Woohyun and Jang, Wonjun and Lee, Doyu and Lee, Jhinhwan and Youn, Sung Woo and Byun, HeeSu and Youm, Dojun and Semertzidis, Yannis K.},
  journal = {Phys. Rev. Appl.},
  volume = {17},
  issue = {6},
  pages = {L061005},
  numpages = {6},
  year = {2022},
  month = {Jun},
  publisher = {American Physical Society},
  doi = {10.1103/PhysRevApplied.17.L061005},
  url = {https://link.aps.org/doi/10.1103/PhysRevApplied.17.L061005}
}

@article{Gavilan-Martin:2025aa,
	author = {Gavilan-Martin, Daniel and {\L}ukasiewicz, Grzegorz and Padniuk, Mikhail and Klinger, Emmanuel and Smolis, Magdalena and Figueroa, Nataniel L. and Jackson Kimball, Derek F. and Sushkov, Alexander O. and Pustelny, Szymon and Budker, Dmitry and Wickenbrock, Arne},
	journal = {Nature Communications},
	number = {1},
	pages = {4953},
	title = {Searching for dark matter with a spin-based interferometer},
	volume = {16},
	year = {2025}}

@article{PhysRevD.88.035020,
	author = {Lamoreaux, S. K. and van Bibber, K. A. and Lehnert, K. W. and Carosi, G.},
	journal = {Phys. Rev. D},
	month = {Aug},
	pages = {035020},
	title = {Analysis of single-photon and linear amplifier detectors for microwave cavity dark matter axion searches},
	volume = {88},
	year = {2013}}

@article{Sikivie1998Caustic,
 author={Sikivie, Pierre},
 title={Caustic rings of dark matter},
 journal={Phys. Lett. B}, volume={432}, pages={139--144}, year={1998},
 doi={10.1016/S0370-2693(98)00595-4},
 eprint={astro-ph/9705038}, archivePrefix={arXiv}
}

@article{Imhof1961,
  author  = {Imhof, J. P.},
  title   = {Computing the distribution of quadratic forms in normal variables},
  journal = {Biometrika},
  volume  = {48},
  number  = {3/4},
  pages   = {419--426},
  year    = {1961},
  doi     = {10.1093/biomet/48.3-4.419}
}

@article{LugannaniRice1980,
  author  = {Lugannani, Robert and Rice, Stephen},
  title   = {Saddle point approximation for the distribution of the sum of independent random variables},
  journal = {Advances in Applied Probability},
  volume  = {12},
  number  = {2},
  pages   = {475--490},
  year    = {1980},
  doi     = {10.2307/1426607}
}

@misc{Bao2026,
    author = "Bao, Yunjia and Cheong, Dhong Yeon and Rodd, Nicholas L. and Takach, Joey and Wang, Lian-Tao and Zhou, Kevin",
    title = "{Continuous Measurement of Quantum Axion Dark Matter}",
    eprint = "2610.30250",
    archivePrefix = "arXiv",
    primaryClass = "hep-ph",
    year = "2026"
}

@article{Mandel1959,
  author  = {Mandel, L.},
  title   = {Fluctuations of Photon Beams: The Distribution of the Photo-Electrons},
  journal = {Proc. Phys. Soc.},
  volume  = {74},
  number  = {3},
  pages   = {233},
  year    = {1959},
  doi     = {10.1088/0370-1328/74/3/301}
}

@book{Goodman2015,
  author    = {Goodman, Joseph W.},
  title     = {Statistical Optics},
  edition   = {2nd},
  publisher = {Wiley},
  address   = {Hoboken, NJ},
  year      = {2015}
}

@article{Yamada:2026aa,
  author    = {Yamada, Kyohei},
  title     = {Stochastic effect on ultralight dark matter searches with astronomical polarized sources},
  journal   = {Phys. Rev. D},
  volume    = {114},
  pages     = {103001},
  year      = {2026},
  doi       = {10.1103/t57j-7ygv}
}

\appendix
\section{Symbols and abbreviations}
\label{app:symbols}

Tables\,\ref{tab:symbols} and \ref{tab:symbols2} list the symbols used in this work, grouped by the section in which they are introduced, and Table\,\ref{tab:abbreviations} lists the abbreviations.

\begin{table*}[p]
\centering
\caption{Symbols used in this work. Numerical values are those adopted in the calculations. Roman numerals give the section in which a symbol is introduced.}
\label{tab:symbols}
\small
\begin{tabular}{l l l}
\hline\hline
Symbol & Meaning & Value used \\
\hline
\multicolumn{3}{l}{\textit{Axion field and halo model (Sec.\,\ref{subsec:field})}}\\
$\rho_{\mathrm{DM}}$ & Local dark-matter density & $0.45\,\mathrm{GeV/cm^3}$ \\
$m_a$, $\nu_a=m_a/2\pi$ & Axion mass and Compton frequency & \\
$a(\mathbf{x},t)$ & Axion field & \\
$A_j$, $\phi_j$ & Amplitude and random phase of velocity mode $j$ & \\
$\mathbf{k}_j$, $\omega_j$, $\mathbf{v}_j$ & Wave vector, angular frequency, and velocity of mode $j$ & \\
$u=\omega/m_a-1$ & Kinetic energy in units of the rest-mass energy & $\sim10^{-6}$ \\
$D_a(u)$, $\mathcal{D}_a(\nu)$ & Axion lineshape as a function of $u$ and of frequency & Standard Halo Model \\
$v_{\mathrm{rms}}$ & rms velocity of the halo in the Galactic rest frame & $9.0\times10^{-4}$ ($270\,\mathrm{km/s}$) \\
$z=v_{\mathrm{lab}}/v_{\mathrm{rms}}$ & Laboratory speed relative to the halo, in units of $v_{\mathrm{rms}}$ & 0.85 \\
$Q_a$ & Axion quality factor & $\sim10^{6}$ \\
$\tau_c\sim Q_a/\nu_a$ & Axion coherence time & $\sim1\,\mathrm{ms}$ at 1\,GHz \\
$g_{a\gamma\gamma}$ & Axion--photon coupling constant & \\
$N_m$, $a_0$, $\mathcal{R}_j$ & Number of simulated modes; field amplitude; Rayleigh amplitude & \\
\multicolumn{3}{l}{\textit{Spectral-power statistics and signal (Secs.\,\ref{subsec:power} and \ref{subsec:cases})}}\\
$X_a$, $Y_a$ & Quadratures of the axion-induced field in a frequency bin & \\
$\sigma^2(\nu)=\mathcal{D}_a(\nu)/2$ & Variance of each axion quadrature & \\
$P_a(\nu)$ & Axion-induced power in a bin & \\
$\chi^2$, $\chi'^2(\lambda)$ & Chi-square distribution (subscript: degrees of freedom); noncentral version & \\
$N$ & Number of independent measurements averaged (Sec.\,\ref{subsec:power}) & \\
$T$ & Total observation time & \\
$\Delta\nu$ & Frequency-bin width (resolution bandwidth) & \\
$S(\nu;\nu_a)$ & Mean axion signal power in a bin centered at $\nu$ & \\
$P_{\mathrm{sig}}$ & Total axion-induced power delivered by the cavity & \\
$i$, $k$ & Indices of frequency bins and cases & \\
\multicolumn{3}{l}{\textit{Linear-amplifier readout (Sec.\,\ref{sec:amplifier})}}\\
$X$, $Y$; $X_n$, $Y_n$ & Measured quadratures; noise quadratures & \\
$B_n=k_BT_{\mathrm{sys}}\Delta\nu$ & Mean noise power in one bin & \\
$T_{\mathrm{sys}}$ & System noise temperature & 0.1--0.2\,K \\
$\nu_c$ & Cavity resonance frequency & 1.1\,GHz \\
$Q_c$, $Q_L=Q_c/(1+\kappa)$ & Unloaded and loaded cavity quality factors & $Q_c=10^{5}$--$10^{7}$ \\
$\kappa$ & Antenna coupling & 2 (reference) \\
$\Delta\nu_{\mathrm{sig}}$ & Full width at half maximum of the response shape & \\
$r=\Delta\nu/\Delta\nu_{\mathrm{sig}}$ & Resolution bandwidth in units of the signal width & \\
$N_{\mathrm{eff}}$ & Effective number of averages after horizontal combination & $1$ to $\sim10^{6}$ \\
$N_{\mathrm{rec.}}$ & Number of independent spectra averaged & 1 \\
$w_i$, $C_w$ & Weight of bin $i$; normalization, $\sum_iw_i=1$ & \\
$\mathcal{L}_c(\nu)$ & Cavity power response & \\
$S_i=P_{\mathrm{sig}}w_i$ & Mean axion power in bin $i$ & \\
$\mathcal{A}=P_{\mathrm{sig}}/B_n$ & Total signal in units of the single-bin noise power & \\
$P_i$ & Measured power in bin $i$ & \\
$Z$ & Horizontally combined test statistic & \\
\hline\hline
\end{tabular}
\end{table*}

\begin{table*}[p]
\centering
\caption{Symbols used in this work (continued from Table\,\ref{tab:symbols}).}
\label{tab:symbols2}
\small
\begin{tabular}{l l l}
\hline\hline
Symbol & Meaning & Value used \\
\hline
\multicolumn{3}{l}{\textit{Hypothesis test and scan rate (Secs.\,\ref{subsec:linamp_RSNR} and \ref{subsec:linamp_scanrate}, Appendix B)}}\\
$H_0$, $H_0^{(k)}$; $H_1$ & Signal-present (null) hypothesis, for Case $k=2,3$; noise-only hypothesis & \\
$\alpha$ & Probability of missing a true axion signal (Type-I error) & 0.1 \\
$\beta$ & Probability of flagging noise as a candidate (Type-II error) & $10^{-4}$ \\
SNR, RSNR & Signal-to-noise ratio; required SNR & RSNR\,$\geq5.0$ \\
$Z_{\mathrm{cut}}$ & Detection threshold on $Z$ & \\
$g_{a\gamma\gamma}^{(i)}$ & Smallest coupling meeting the detection criteria in Case $i$ & \\
$g_{a\gamma\gamma}^{(2,3)}/g_{a\gamma\gamma}^{(1)}$ & Coupling overestimation factor & \\
$d\nu/dt$ & Scan rate & \\
$Q_{\mathrm{eff}}=(1/Q_L+1/Q_a)^{-1}$ & Effective quality factor & \\
$\Delta\nu_{\mathrm{tune}}$, $F$ & Tuning step; overlap factor & $F\gtrsim2$ \\
$\Delta t$ & Dwell time per tuning step & \\
$\tilde{N}$ & $N_{\mathrm{eff}}$ (linear amplifier) or $N_s$ (SPD), Appendix B & \\
$g_0$; $Q_{c,0}$, $\kappa_0$, $N_{\mathrm{eff},0}$ & Baseline target coupling; reference configuration & $10^{5}$, 2, $3\times10^{5}$ \\
$^{*}$ & Value at the scan-rate optimum (e.g., $Q_L^{*}$, $\kappa^{*}$, $M^{*}$) & \\
\multicolumn{3}{l}{\textit{Single-photon detection (Sec.\,\ref{sec:photon_counting})}}\\
$\tau_{\mathrm{int}}$ & Integration time & \\
$N_s$ & Number of measurement samples of duration $1/\Delta\nu_D$ & $N_{s,0}=3\times10^{5}$ \\
$M$ & Effective measurement number in $N_s$ samples & \\
$\xi(Q_L)$ & Independent measurements per sample, $M\approx\xi N_s$ (Appendix B) & \\
$\varepsilon_k$ & Eigenvalues of the axion-field covariance in $N_s$ samples (Appendix C) & \\
$\Delta\nu_D$ & Detector bandwidth & 0.1\,MHz \\
$\Gamma_a$, $\Gamma_b$ & Axion-induced and background count rates & \\
$\Gamma_{\mathrm{dark}}$, $\Gamma_{\mathrm{th}}$ & Dark-count rate; thermal-photon count rate & 0.1--1\,kHz; $\approx43\,\mathrm{kHz}$ \\
$N_a$, $N_b$ & Mean axion and background counts in $\tau_{\mathrm{int}}$ & \\
$N_{\mathrm{dark}}$, $N_{\mathrm{th}}$ & Mean dark and thermal counts in $\tau_{\mathrm{int}}$ & \\
$\eta$ & Total detection efficiency & 1 \\
$n_{\mathrm{th}}$ & Thermal photon occupation number & 0.43 (1\,GHz, 40\,mK) \\
$T_{\mathrm{phys}}$ & Physical temperature & 40\,mK \\
$\Lambda_{\mathrm{th}}$, $\Lambda_a$ & Integrated thermal and axion-induced intensities & \\
$\ell$ & Index of measurement intervals of duration $\tau_{\mathrm{int}}$ & \\
$n_0$, $n_\ell$ & Background-only count; count in interval $\ell$ & \\
$\lambda_{\mathrm{th}}$ & Realization of $\Lambda_{\mathrm{th}}$ & \\
$a_\ell(t)$, $b_\ell(t)$ & Axion-induced and thermal field amplitudes in interval $\ell$ & \\
$I_\ell$ & Integrated intensity in interval $\ell$ & \\
$\sigma_b^2$ & Variance of the background count & \\
\multicolumn{3}{l}{\textit{Benchmarks (Sec.\,\ref{sec:benchmark})}}\\
$N^{0}$, $M^{0}$ & Reference numbers from the Case-1 dwell times & \\
$d\nu^{0}/dt$, $d\nu^{*}/dt$ & Scan rates for Case 1 and Case 3 & \\
\hline\hline
\end{tabular}
\end{table*}

\begin{table}[h!]
\centering
\caption{Abbreviations used in this work.}
\label{tab:abbreviations}
\begin{tabular}{l l}
\hline\hline
Abbreviation & Meaning \\
\hline
CP & Charge conjugation and parity \\
DFSZ & Dine--Fischler--Srednicki--Zhitnitsky \\
KSVZ & Kim--Shifman--Vainshtein--Zakharov \\
LA & Linear amplifier (Appendix B) \\
NSR & Normalized scan rate \\
PDF & Probability density function \\
QCD & Quantum chromodynamics \\
RBW & Resolution bandwidth \\
rms & Root mean square \\
RSNR & Required signal-to-noise ratio \\
SNR & Signal-to-noise ratio \\
SPD & Single-photon detection \\
\hline\hline
\end{tabular}
\end{table}

\clearpage
\section{Scan-rate optimization at a fixed target coupling}

In this appendix, $\tilde{N}$ stands for $N_{\mathrm{eff}}$ for the linear amplifier (LA) and for the number of measurement samples, $N_s$, for the single-photon-detection (SPD) readout. For SPD, the required SNR is evaluated using the effective measurement number $M(N_s,Q_L)$. We retain $\tilde{N}$ below to express the dwell time explicitly, while reporting the SPD optimization in terms of $M$ and its optimum $M^*$ in the main text.
\begin{equation}
    \begin{gathered}
      \frac{d\nu}{dt}=\frac{\Delta\nu_{\mathrm{tune}}}{\Delta t}\,,\\[2pt]
      \Delta\nu_{\mathrm{tune}}=\frac{\nu_c}{FQ_{\mathrm{eff}}}\,,\\[2pt]
      \Delta t=\begin{cases}1/\Delta\nu & \mathrm{LA},\\[2pt] \tilde{N}/\Delta\nu_D & \mathrm{SPD}\,.\end{cases}
    \end{gathered}
\end{equation}
Substituting the readout-specific dwell times into the tuning-step relation gives
\begin{equation}
    \frac{d\nu}{dt}\propto\begin{cases}\Delta\nu/Q_{\mathrm{eff}},&\mathrm{LA},\\[2pt]\Delta\nu_D/(Q_{\mathrm{eff}}\tilde{N}),&\mathrm{SPD}\,.\end{cases}
    \label{eq:appB_R}\end{equation}
At fixed target coupling and fixed readout parameters, the SNR scales differently with the two dwell times:
\begin{equation}
\begin{aligned}\left.\mathrm{SNR}\right|_{\mathrm{LA}}&\propto\frac{\kappa}{1+\kappa}\,\frac{Q_{\mathrm{eff}}}{\Delta\nu\sqrt{\tilde{N}}},\\[2pt]\left.\mathrm{SNR}\right|_{\mathrm{SPD}}&\propto\frac{\kappa}{1+\kappa}\,Q_{\mathrm{eff}}\sqrt{\tilde{N}}\,.\end{aligned}
    \label{eq:appB_snr1}
\end{equation}
The LA scaling follows from Eq.\,\eqref{eq:snr_combined}, with noise power per bin proportional to $\Delta\nu$. For SPD, $N_a\propto \tilde{N}$ and $\sigma_b\propto\sqrt{\tilde{N}}$ at fixed detector bandwidth and background rates. Readout-dependent constants are suppressed.

At the sensitivity boundary, the SNR of each readout equals the RSNR evaluated at that sample number:
\begin{equation}
    \mathrm{SNR}(\tilde{N},\kappa;Q_L)=\mathrm{RSNR}(\tilde{N};Q_L)\,.
    \label{eq:appB_boundary}
\end{equation}
Combining Eqs.\,\eqref{eq:appB_R}--\eqref{eq:appB_boundary} along this boundary yields
\begin{equation}
    \frac{d\nu}{dt}\;\propto\;
    \frac{\kappa/(1+\kappa)}{\mathrm{RSNR}(\tilde{N};Q_L)\sqrt{\tilde{N}}}\,.
    \label{eq:appB_result}\end{equation}
Equation\,\eqref{eq:appB_result} reproduces Eq.\,\eqref{eq:scanrate_opt} for LA. For SPD, restoring the coupling dependence, $\mathrm{SNR}|_{\mathrm{SPD}}\propto g_{a\gamma\gamma}^{2}\,[\kappa/(1+\kappa)]\,Q_{\mathrm{eff}}\sqrt{\tilde{N}}$, and eliminating $\tilde{N}$ with Eq.\,\eqref{eq:appB_boundary} instead gives Eq.\,\eqref{eq:SPD_SR}.

The main text expresses the SPD result in terms of $M$ instead of $\tilde{N}=N_s$. At fixed $Q_L$, $M\approx1$ for small $N_s$ and increases monotonically with $N_s$ beyond this plateau [Fig.\,\ref{fig:Gamma shape parameter}]. In the $M>1$ regime considered here, the two parameterizations are therefore equivalent. In the thermal-background-dominated regime, the non-Gaussianity of the count distribution arises mainly from the axion intensity. The RSNR is therefore mainly a function of $M$, with a weak residual $Q_L$ dependence at intermediate $M$ [Fig.\,\ref{fig:coupling_overestimate_1GHz}]. This residual dependence arises because the same $M$ requires more samples $N_s$ at higher $Q_L$, so the background count is larger and its statistics are closer to Gaussian.

For large $N_s$, $M$ approaches proportionality to $N_s$, $M\approx\xi(Q_L)\,N_s$, where $\xi(Q_L)$ is the number of statistically independent measurements per sample. Substituting this into Eq.\,\eqref{eq:appB_result} gives
\begin{equation}
    \frac{d\nu}{dt}\propto\sqrt{\xi(Q_L)}\,\frac{\kappa/(1+\kappa)}{\mathrm{RSNR}(M;Q_L)\sqrt{M}}\,,
    \label{eq:appB_SPD_M}
\end{equation}
which is Eq.\,\eqref{eq:SPD_scanrate_opt} up to the prefactor $\sqrt{\xi(Q_L)}$. At fixed $Q_L$ this prefactor is constant, so $M^*$ is set mainly by the statistical cost factor of Fig.\,\ref{fig:spd_N_opt}. Near $M\approx3$--4, $M$ has not fully reached the proportional regime, so Eq.\,\eqref{eq:appB_SPD_M} is approximate there. The numerical optimization uses the full map $M(N_s,Q_L)$ and does not rely on this approximation. The minimum of the statistical cost factor lies at $M\approx3$--4 for $10^5\leq Q_L\leq10^7$ and decreases slowly at higher $Q_L$. The $Q_L$ dependence of $\xi$, and hence its residual $\kappa$ dependence, is retained in the numerical optimization over $\kappa$ and $M$. When $\mathrm{RSNR}\to5.0$ and $Q_L\ll Q_a$, both readouts recover the reference coupling dependence $\kappa^2/(1+\kappa)^3$, maximized at $\kappa=2$.

\section{Exact photon-count distribution}

\begin{figure}[h!]
\includegraphics[width=\linewidth]{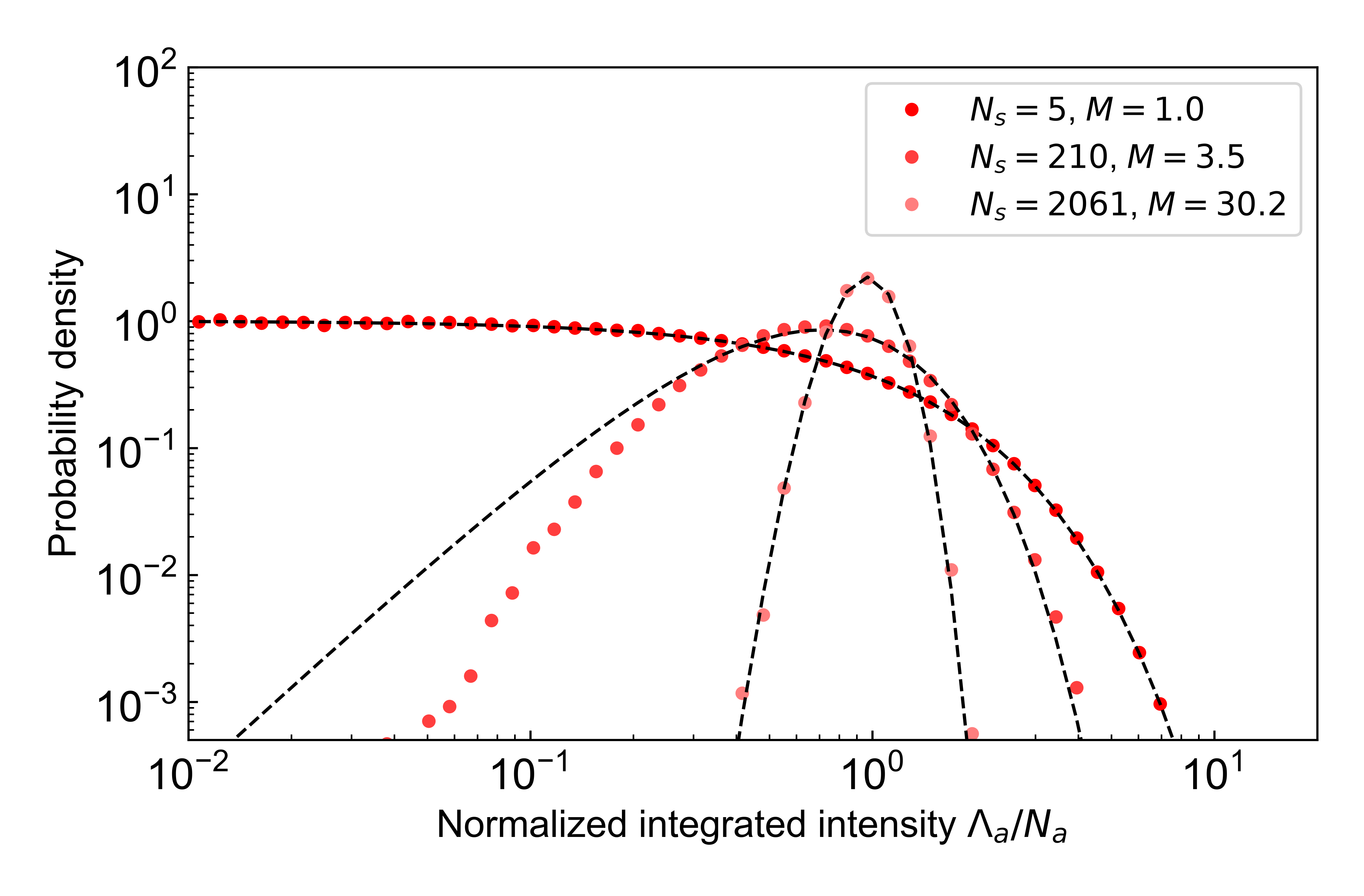}
\caption{Distribution of the axion-only integrated intensity $\Lambda_a$, normalized to its mean $N_a$, at $Q_L=10^5$ for $N_s=5$, $210$, and $2061$ ($M\approx1.0$, $3.5$, and $30$). Points show the field simulation and dashed curves the moment-matched Gamma distribution with the same $M$.}
\label{fig:gamma_check}
\end{figure}

The SPD RSNR of Sec.\,\ref{sec:photon_counting} is computed without the Gamma approximation, from the exact count distribution of Ref.\,\cite{Bao2026} extended to include thermal photons. Within a window of $N_s$ samples, the axion-induced field is a complex Gaussian vector whose covariance is set by the cavity-filtered axion spectrum. In the eigenbasis of this covariance, with eigenvalues $\varepsilon_k$ normalized so that $\sum_k\varepsilon_k=N_s$, the axion-induced and thermal fields add mode by mode, and the count in the window follows
\begin{equation}
n_\ell\sim\mathrm{Poisson}(N_{\mathrm{dark}})+\sum_{k=1}^{N_s}\mathrm{Geom}\!\left(n_{\mathrm{th}}+\frac{N_a\varepsilon_k}{N_s}\right),
\label{eq:appC_exact}
\end{equation}
where $\mathrm{Geom}(\mu)$ is a geometric distribution with mean $\mu$. When $M$ eigenvalues equal $N_s/M$ and the others vanish, Eq.\,\eqref{eq:appC_exact} reduces to the negative-binomial form underlying the Gamma approximation. The same eigenvalues give $M=N_s^2/\sum_k\varepsilon_k^2$, consistent with the moment-matched map of Fig.\,\ref{fig:Gamma shape parameter}. Figure\,\ref{fig:gamma_check} compares the simulated distribution of $\Lambda_a$ with the moment-matched Gamma distribution at $Q_L=10^5$. The two agree closely at $M\approx1$ and for large $M$, whereas at intermediate $M$ the simulated density falls off faster at low intensity. This low-intensity region sets the miss probability $\alpha$ and causes the difference between the open circles and the solid curves in Fig.\,\ref{fig:coupling_overestimate_1GHz}.

\end{document}